\documentclass[
a4paper,				
english
]{extarticle}

\newif\ifshow
\showtrue   

\newif\ifmarkchanges
\markchangestrue   

\makeatletter
\title{Efficient Simulation of Texture Evolution using Optimal Sampling}\let\Title\@title 
\date{\today}\let\Date\@date
\makeatother
\newcommand{\keywords}{rotation group SO(3),crystallographic texture analysis,harmonic analyis,Wigner-D functions,generalized spherical harmonics,tangent space basis,tangent bundle frame,vector fields on SO(3),differential operators,compactification,texture evolution,plastic deformation,optimal sampling,discrepancy}

\usepackage{header}
\usepackage{headerFormulas}

\begin{document}

\setcounter{section}{0}
\setcounter{subsection}{1}

\author{Ralf
  Hielscher\orcidlink{0000-0002-6342-1799}%
  \thanks{ralf.hielscher@math.tu-freiberg.de}~,~%
  Erik Wünsche \orcidlink{0000-0001-5178-6654}%
  \thanks{erik.wuensche@math.tu-freiberg.de}}

\maketitle
\begin{abstract}
  During plastic deformation, every crystallite rotates, and the orientation
  distribution function (ODF) of the specimen changes accordingly.
  Mathematically, this texture evolution is described by a transport equation
  for the ODF, driven by the orientation-dependent spin field of the chosen
  deformation model. We use this formal description as the common basis
  on which we derive and compare two numerical methods.
  The harmonic method expresses the transport equation in the harmonic domain
  and solves it for arbitrary initial ODFs by fast Fourier techniques. The
  particle method approximates the initial ODF by a discrete set of
  orientations, follows their rotation during the deformation, and finally
  estimates the deformed ODF from them.
  The key question of the particle method is how best to approximate an ODF by a
  set of orientations. To this end, we propose an optimal sampling method that
  generalizes the approach of Knezevic et al.: instead of the plain distance
  between harmonic coefficients, it minimizes the $\Lp{2}$-discrepancy, an error
  measure that we show to be far more sensitive. In numerical simulations,
  the harmonic method is the most accurate, and the particle method needs about
  ten times fewer orientations with optimal samples than with random samples
  to reach the same accuracy. All methods are implemented in MTEX~7.2.0
  and are tested on the deformation of magnesium and olivine.
\end{abstract}




\section{Introduction}

The plastic deformation of polycrystalline materials such as metals or minerals is a central topic in materials science and geology, since it directly governs the macroscopic mechanical properties of the material.
During plastic deformation, the individual crystallites rotate, and with them the crystallographic texture of the specimen changes.
The texture of a specimen at a given point in time is usually described by the orientation distribution function (ODF)~\cite{Bunge1982,Morawiec2004}, a function which only depends on the crystal orientation as variable.
Hence, plastic deformation changes the ODF.

This evolution of the ODF is driven by the rotational motion of the individual crystals~\cite{Bunge1969}.
Several model classes are used to compute this rotational motion, ranging from classical Taylor and Sachs models~\cite{Taylor1938,Bishop1951a,Bishop1951b,Sachs1928} to relaxed-constraint and grain-interaction models~\cite{Kocks1982,VanHoutte2005}, self-consistent schemes such as VPSC~\cite{Lebensohn1993}, and full-field approaches such as crystal plasticity finite element methods~\cite{Asaro1985,Kalidindi1992,Du2023} or FFT-based full-field crystal plasticity models~\cite{Lebensohn2001,Lebensohn2012}.
Although these models differ in how they determine the rotation of the individual crystallites from the imposed deformation, they provide, either explicitly or implicitly, crystallite reorientation rates that can be interpreted at the level of orientation space as an orientation-dependent spin field.

Irrespective of the model, the ODF is then usually represented by a finite set of orientations, and these orientations are transported along the spin field, see~\cite{Wright1990,Kalidindi1992,Lebensohn1993}.
We refer to this approach in \Cref{sec:ParticleMethod} as the particle method.
Its accuracy hinges on the number of orientations:
too few orientations represent the ODF poorly, while too many make the simulation computationally expensive.
This raises the question of how many orientations are needed to represent the texture well.

Many works have examined this question in detail for specific textures.
For a rolled aluminium sheet, Wright and Adams~\cite{Wright1990} found that $100$ orientations suffice to identify the main texture components, whereas reliable peak heights require about $2400$.
Baudin and Penelle~\cite{Baudin1993} observed the same for an Fe--3\%Si sheet, with about $1000$ orientations for the peak heights.
Pospiech et al.~\cite{Pospiech1994} proposed a criterion that estimates the minimum number of required orientations by monitoring how much the ODF still changes when further orientations are added.
Using this approach, Baudin et al.~\cite{Baudin1995} confirmed the numbers for the Fe--3\%Si sheet and obtained $600$ orientations for a Ti--4Al--6V alloy.
These studies agree that the answer depends on the sharpness of the texture, since weaker textures require more orientations, and of course on the desired accuracy.


There are two strategies to reduce the sampling error of the particle method: the harmonic method and optimal sampling. We improve both in this paper.

\paragraph{Harmonic Method.} %
So far, the ODF has been represented by a set of orientations.
Instead, the first strategy relies on interpreting the ODF as a time- and orientation-dependent function $f\colon\IR_{+}\times\SO3 \to \IR$, where $\SO3$ denotes the orientation space.
That is, at any fixed time $t\geq0$, the function $f(t,\cdot)$ is an ordinary ODF, and taking a snapshot of the evolution every second yields the sequence of ODFs
\[ f(0,\cdot) \leadsto f(1,\cdot) \leadsto f(2,\cdot) \leadsto f(3,\cdot) \leadsto f(4,\cdot) \leadsto f(5,\cdot) \leadsto \dots .\]
Similarly, the spin field describing the small changes of the crystal orientations is also time- and orientation-dependent.
It is a vector field $\vec\Omega\colon\IR_{+}\times\SO3\to\IR^{3}$, i.e.\ a function that assigns to every crystal orientation at every time the corresponding infinitesimal change of orientation, described by the so-called rotation vector.
Following~\cite{Morawiec2004}, the rotation vector is closely related to the spin tensor $\mat W$ used by many deformation models, as $\mat W = -\epsilon\cdot\vec\Omega$, where $\epsilon$ denotes the Levi-Civita tensor.
Describing the deformation by differential equations, the evolution of the ODF $f$ is governed by the transport equation, cf.~\cite{Clement1979,Morawiec2004},
\begin{equation}\label{eq:TransportGleichung}
  \partial_t f(t,\mat R) = - \div\big(f(t,\mat R) \cdot \vec\Omega(t,\mat R)\big),
\end{equation}
with initial ODF $f_{0} = f(0,\cdot)\colon \SO3 \to \IR$.
Here, $t$ denotes the time and $\mat R$ the crystal orientation.

Since analytical solutions of this partial differential equation are known only for simplified or highly symmetric situations, see~\cite{Ribe2018} and \Cref{sec:OlivineExample}, numerical methods such as the explicit Euler method are required for finding a numerical solution, see~\cite{Bunge1984,Bunge1986,Kalidindi2005} and \Cref{sec:HarmonicEulerMethod}.
To this end, the ODF itself and the vector field $\vec\Omega$ are expanded into series of generalized spherical harmonics.
New in our approach is how the spin field is handled.
We represent $\vec\Omega$ as a harmonic vector field on $\SO3$, as introduced in~\cite{Hielscher2026b}.
Note that harmonic vector fields are a fundamental part of \texttt{MTEX}~7.2.0~\cite{MTEX}.
The key idea is simple: a vector field on $\SO3$ is described by its three rotation-vector components.
Each component is an ordinary orientation-dependent function and can therefore be expanded into generalized spherical harmonics, just like an ODF.
This allows for efficient evaluation by means of fast $\SO3$-Fourier algorithms~\cite{Bunge1982,Potts2009,Kostelec2008,Hielscher2026}.
Gradient, divergence and curl then act directly on the harmonic coefficients, which we use to compute the divergence of $f\cdot\vec\Omega$ in~\eqref{eq:TransportGleichung} efficiently.
In~\cite{Hielscher2026c}, we explain this harmonic vector field framework in crystallographic terms, from rotation vectors and spin tensors as the tangent vectors of the orientation space to the behaviour of vector fields under crystal and specimen symmetry.

\paragraph{Optimal Sampling.} %
In the second strategy, described in \Cref{sec:Compactification,sec:ParticleOptimalSampling}, we keep the particle method but address its sampling error directly.
Instead of a large set of randomly drawn orientations, we transport a small set of suitably arranged orientations that represent the ODF reasonably well, cf.~the work of Knezevic~\cite{Knezevic2015,Eghtesad2018,Knezevic2024} and related approaches~\cite{Schaeben2016,Biswas2020,Toth1992,Boehlke2006}.

The goal is to find a minimal set of orientations that approximates a given ODF with a given accuracy.
Most existing approaches share a common structure: the orientations, their volume fractions, or both minimize a functional that measures how well the weighted orientation set reproduces the ODF.
They differ in this functional.
Knezevic et al.~\cite{Knezevic2015,Eghtesad2018} fit the volume fractions of a fixed set of orientations such that the harmonic coefficients of the weighted orientation set match those of the ODF, i.e.\ they minimize the plain $\Lp{2}$-distance between the two, an approach they call \emph{compactification}.
Later, they extended this to a nonlinear optimization that adjusts the orientations as well~\cite{Knezevic2024}.
B\"ohlke et al.~\cite{Boehlke2006} and Schaeben et al.~\cite{Schaeben2016} likewise fit volume fractions, but they compare the ODF with a smoothed version of the weighted orientation set, in which every orientation is replaced by a kernel function, i.e.\ a texture component of fixed halfwidth.
Gr\"af~\cite{Graef2012,Graef2013} computes optimal point sets by minimizing the $\Lp{2}$-discrepancy, which measures in the mean-square sense whether every ball in orientation space contains the volume fraction prescribed by the ODF.
This approach comes from numerical analysis and has, to our knowledge, not yet been applied to texture analysis.

This raises two questions: which functional measures the quality of an orientation set reliably, and which of the reliable ones can be minimized fast?
In the \hyperref[sec:WhyDiscrepancy]{Appendix}, we examine the sensitivity of several error measures and find that, among those that can be evaluated cheaply, the $\Lp{2}$-discrepancy is by far the most sensitive.
We therefore compute optimal samples with respect to the $\Lp{2}$-discrepancy rather than the plain $\Lp{2}$-distance.
Minimizing it is an optimization problem on $\SO3$, which we solve by gradient-based quasi-Newton methods.
The gradients required for this are computed efficiently within the harmonic framework introduced in~\cite{Hielscher2026b} and explained in~\cite{Hielscher2026c}.

\paragraph{Results.}
The harmonic method is more accurate than the particle method: for the olivine example of \Cref{sec:OlivineExample}, which allows us to compute an exact solution, its error stays below that of the particle method throughout the simulation.
Nevertheless, the harmonic method is essentially a discrete method as well, only in a different way.
An ODF of fixed bandwidth is described by finitely many harmonic coefficients or, equivalently, by its values at the orientations of a suitable quadrature grid, and the $\SO3$-Fourier transform converts one description into the other.
Seen this way, the harmonic method follows the ODF at the quadrature grid, i.e. orientations that stay fixed in orientation space, whereas the particle method moves its orientations along the spin field.

In \Cref{sec:NumericalComparison} we show that optimal sampling reduces the number of orientations required by the particle method by a factor of eight compared with random sampling, at comparable accuracy.

\section{Example: Rolled Magnesium under Uniaxial Tension}\label{sec:MagnesiumExample}
Throughout this paper, we use the following deformation example to test and compare the different algorithms.
The specimen is a rolled hexagonal magnesium sheet with a basal fibre texture, deformed at a temperature of $250^\circ\mathrm{C}$.
Its texture is described by a fibre ODF with fibre axis $\vec c\parallel\vec z$ and halfwidth $20^{\circ}$.
This is a deliberately simple texture, see the $c$-axis pole figure in \Cref{fig:InitialODFMg} and the three-dimensional plot in \Cref{fig:MgODF}.

\begin{figure}[H]
  \centering
  \rowlabelgraphics[0.0031\textwidth]{rotation vector}{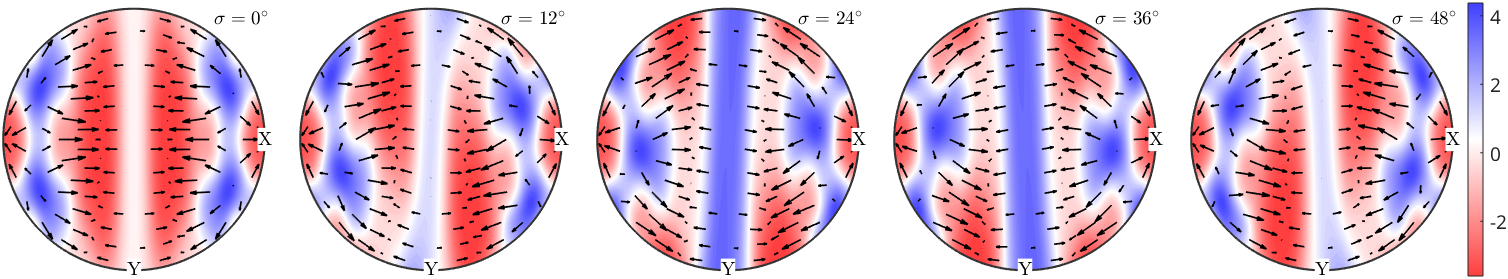}\\[0.6em]
  \setlength{\figImgW}{0.91454\textwidth}%
  \setlength{\figImgH}{0.18661\figImgW}
  \setlength{\figBarH}{\dimexpr 2\figImgH+1pt+0.6em\relax}%
  \setlength{\figBarH}{1.03016\figBarH}
  \begin{minipage}[c]{\dimexpr\figImgW+0.05\textwidth\relax}
    \rowlabel[\figImgH]{ODF$_1$}{\includegraphics[width = \figImgW]{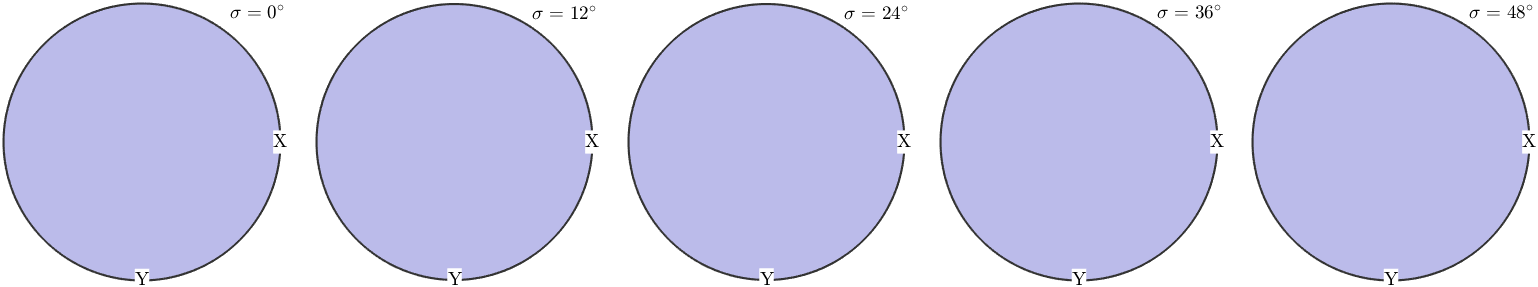}}\\[0.6em]
    \rowlabel[\figImgH]{deformed ODF$_1$}{\includegraphics[width = \figImgW]{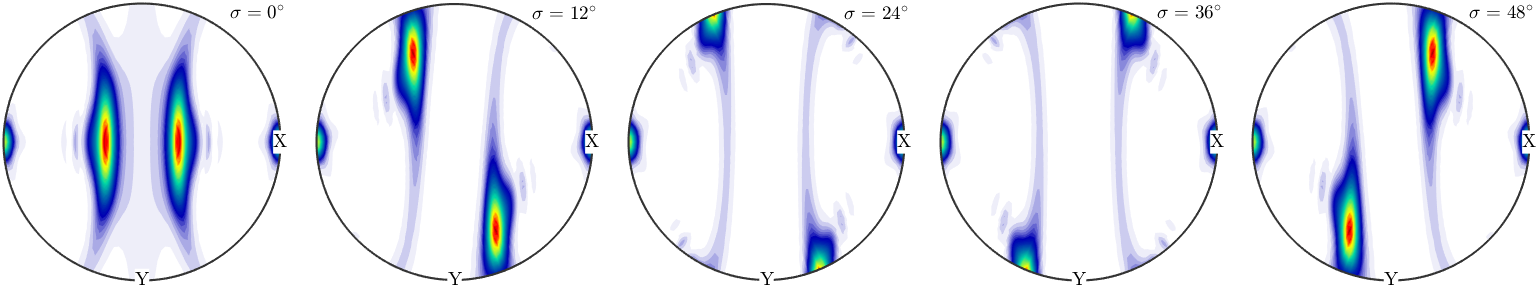}}
  \end{minipage}\hfill
  $\vcenter{\hbox{\includegraphics[height = \figBarH,trim={6.25in 0 0 -0.08in},clip]{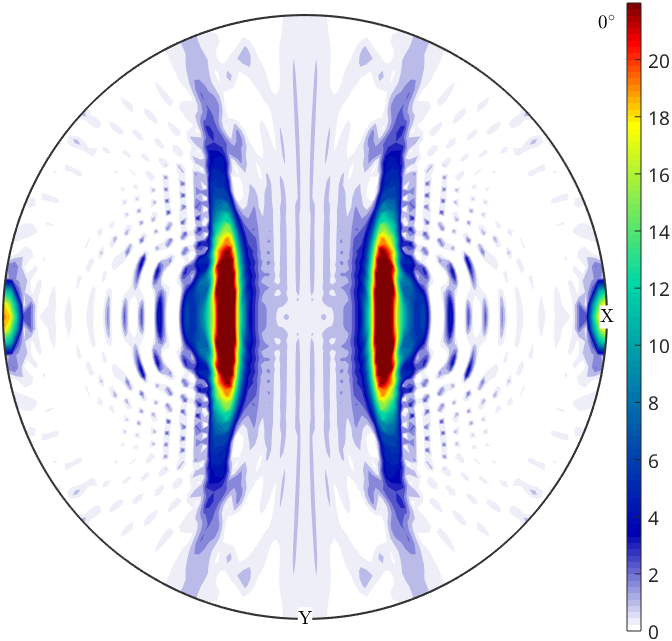}}}$\\[0.6em]
  \begin{minipage}[c]{\dimexpr\figImgW+0.05\textwidth\relax}
    \rowlabel[\figImgH]{ODF$_2$}{\includegraphics[width = \figImgW]{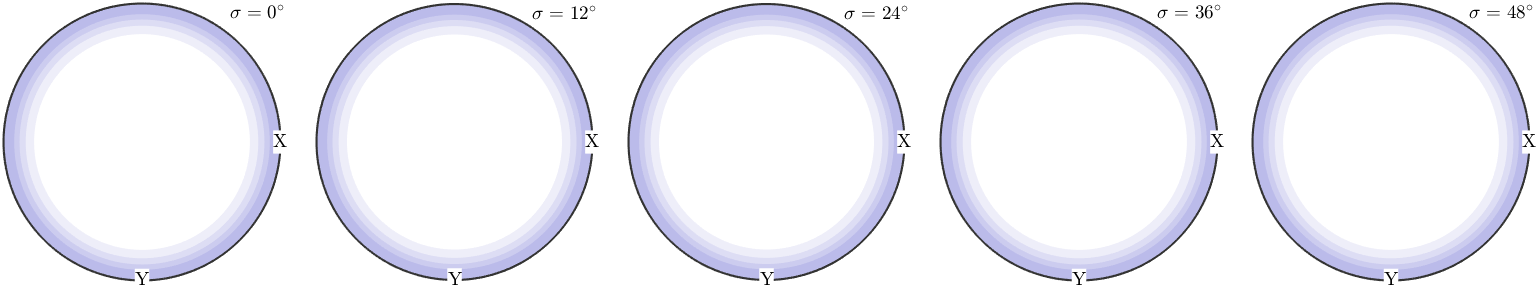}}\\[0.6em]
    \rowlabel[\figImgH]{deformed ODF$_2$}{\includegraphics[width = \figImgW]{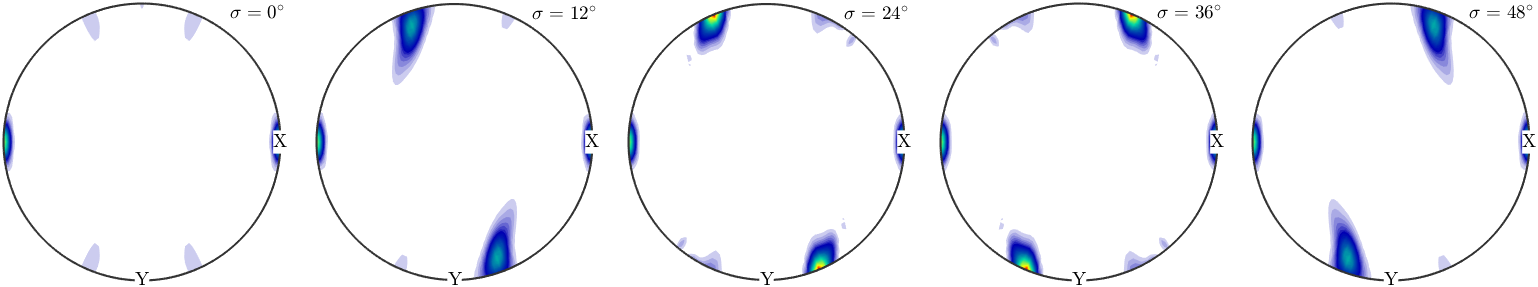}}
  \end{minipage}\hfill
  $\vcenter{\hbox{\includegraphics[height = \figBarH,trim={6.25in 0 0 -0.08in},clip]{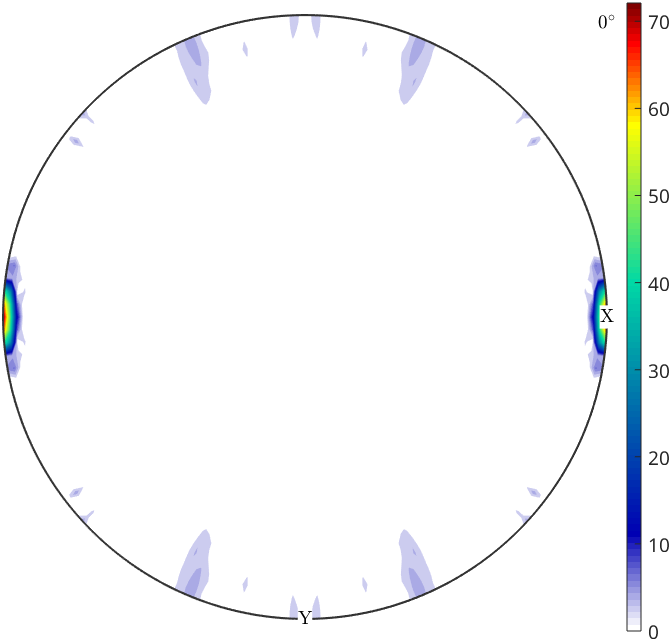}}}$
  \caption{Sigma sections at $\sigma=0^{\circ},12^{\circ},\dots,48^{\circ}$ illustrating how the rotation vector of the magnesium example deforms two simple textures.
      First row: the rotation vector $\vec\Omega$ (arrows) on top of its divergence $\div\vec\Omega$ (colours).
      Second and third rows: the uniform ODF before and after the deformation.
      Fourth and fifth rows: a fictive fibre ODF with $\vec c\perp\vec z$ before and after the deformation.}\label{fig:SimpleDeformationMg}
\end{figure}

We apply a uniaxial tensile deformation along the $x$-direction, stretching the sample to about twice its length and inducing lateral contractions of roughly $30\%$ in the perpendicular directions, i.e.\ by the strain tensor
\[ \eps = \braces*{\begin{smallmatrix} 0.7 & 0 & 0\\ 0 & -0.35 & 0\\ 0 & 0 & -0.35 \end{smallmatrix}}.\]
For simplicity, we assume that the strain rate is time-independent.
The rotation vector obtained by the classical Taylor model is illustrated in the first row of \Cref{fig:SimpleDeformationMg}.

Before we turn to the magnesium texture itself, we illustrate how this rotation vector acts on two simpler textures, see \Cref{fig:SimpleDeformationMg}.
The deformation is simulated with the harmonic method, as explained later in this paper.
The figure shows sigma sections: each section displays, for a fixed angle $\sigma$, the ODF as a function of the direction of the $c$-axis in specimen coordinates, so that the centre of a section corresponds to $\vec c\parallel\vec z$ and its rim to $\vec c\perp\vec z$.

The arrows of the rotation vector indicate how a crystal of the respective orientation rotates, i.e.\ in which direction its orientation moves through the section.
The colours in the background show the divergence $\div\vec\Omega$, which quantifies for each orientation how much the surrounding arrows converge towards it or diverge from it.
A negative divergence indicates a sink where orientations accumulate, while a positive divergence indicates a source where orientations spread out.
The transport equation~\eqref{eq:TransportGleichung} expresses exactly this balance: the ODF changes in time by the net flux $f\cdot\vec\Omega$ of orientations into or out of a small region of the orientation space.

The uniform ODF $f\equiv1$ in the second row makes this most visible.
For this texture, \cref{eq:TransportGleichung} reduces at $t=0$ to $\partial_t f = -\div\vec\Omega$, so that its change is determined by the divergence of the rotation vector alone.
Accordingly, after the deformation (third row) the ODF has grown in the sinks and decreased in the sources of the rotation vector.

The fourth row shows a fibre ODF whose $c$-axes lie perpendicular to the $z$-direction, i.e.\ the counterpart of the basal fibre texture of our example.
The rotation vector transports the orientations along this ring into the sinks on the rim, so that after the deformation (fifth row) the ODF concentrates there, while orientations with $\vec c\parallel\vec z$ remain absent.

In the following sections, we examine how such a texture evolution can be simulated numerically.
Here, we used the harmonic method, which is explained in detail in \Cref{sec:HarmonicEulerMethod}.


\section{The Particle Route}\label{sec:ParticleMethod}

A common approach is the Lagrangian formulation via characteristics, where both time and the distribution of orientations are discretized, see~\cite{Wright1990,Kalidindi1992,Lebensohn1993}.
Here the ODF is approximated by $M$ orientations $\mat R_1^0,\mat R_{2}^{0},\dots,\mat R_M^0$, drawn at random according to the initial ODF $f_0$.
During the deformation, each of these orientations rotates according to the rotation vector $\vec\Omega(t,\mat R_m(t))$ at its current orientation, in other words it is transported along the characteristic flow
\[ \frac{\d{}}{\d{t}}\mat R_{m}(t) = \vec\Omega(t,\mat R_{m}(t)). \]
We compute a numerical solution of this ordinary differential equation by Euler's method.
To this end, we discretize the time interval $[0,T]$ of the deformation into $N$ small time steps of length $h = T/N$.
Then, every orientation $\mat R_m^n$ is rotated by the rotation vector $h\,\vec\Omega(t_n,\mat R_m^n)$, taken at the current time $t_n = nh$ and the current orientation.
In this way, every orientation follows its own path
\[ \mat R_m^0 \leadsto \mat R_m^1 \leadsto \mat R_m^2 \leadsto \mat R_m^3 \leadsto \mat R_m^4 \leadsto \mat R_m^5 \leadsto \dots, \qquad m=1,\dots,M. \]
Written as a formula, this explicit Euler step reads
\begin{equation}\label{eq:DiscretisedCharacteristics}
  \mat R_{m}^{n+1} = \exp_{\mat R_{m}^{n}}\!\big( h \, \vec\Omega(t_{n},\mat R_{m}^{n}) \big), \qquad m=1,\dots,M,
\end{equation}
where the exponential map $\exp_{\mat R}$ denotes the rotation of $\mat R$ by the rotation vector $h\,\vec\Omega$, i.e.\ the rotation about the axis $\vec\Omega(t_{n},\mat R_{m}^{n})$ by the angle $h\,\norm{\vec\Omega(t_{n},\mat R_{m}^{n})}$.

The ODF itself does not enter the time stepping, since each orientation moves independently of all others. Whenever the texture is of interest, the ODF may be reconstructed from the transported orientations, for example by kernel density estimation, cf.~\cite{Hielscher2013,Hielscher2010,Silverman2018,Schaeben2016}.
Both the random sample and its reconstruction introduce an approximation error, which decreases only slowly with the number $M$ of orientations~\cite{Caflisch1998}.
Hence, the particle method requires a large number of orientations, as quantified in \Cref{sec:NumericalComparison}.
Since every orientation has to be transported individually in each time step, the computational cost grows proportionally with this number.
The complete procedure for the time interval $[0,T]$ is summarized in \Cref{alg:ParticleMethod}.

\vspace{0.6cm}
\begin{algorithm}[H]
  \caption{The Particle Method}\label{alg:ParticleMethod}
  \SetAlgoLined
  \KwInput{\begin{tabular}[t]{p{4.5cm}ll}
    $f_{0}\colon\SO3\to\IR$ & Initial ODF \\
    $\vec\Omega\colon[0,T]\times\SO3\to\IR^{3}$ & Rotation vector \\
    $M\in\IN$ & Number of orientations \\
    $N\in\IN$ & Number of time steps
  \end{tabular}
  }
  Draw a random sample $\mathcal R_{M} = \{\mat R_{1}^{0},\mat R_{2}^{0},\dots,\mat R_{M}^{0}\}$ from $f_{0}$. \\
  \For{$n=0$ \KwTo $N-1$}{
    $\mat R_{m}^{n+1} =  \exp_{\mat R_{m}^{n}}\left(\tfrac{T}N \, \vec\Omega(\tfrac{nT}N,\mat R_{m}^{n})\right)$ for all $m=1,\dots,M$
  }
  Estimate $\tilde f$ by kernel density estimation from $\{\mat R_{1}^{N},\mat R_{2}^{N},\dots,\mat R_{M}^{N}\}$. \\
  \KwOutput{Deformed ODF $\tilde f$ at time $T$}
\end{algorithm}
\vspace{0.6cm}

\begin{figure}[H]
  \begin{minipage}{0.98\textwidth}
  \centering
  \begin{subfigure}[t]{0.24\textwidth}
    \centering
    \includegraphics[width = \textwidth]{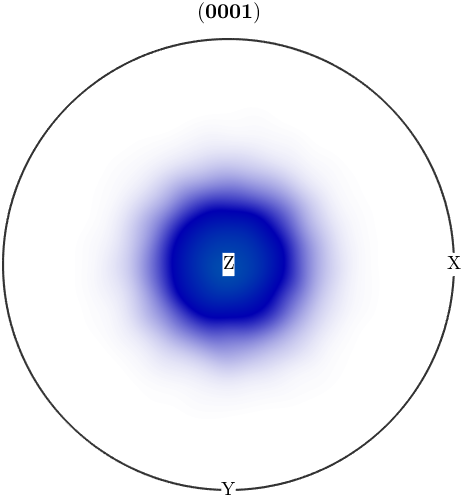}
    \subcaption{Reconstructed initial ODF, $\eps_{\mathrm{eq}}=0$}\label{fig:InitialRandomODFMg}
  \end{subfigure}
  \begin{subfigure}[t]{0.24\textwidth}
    \centering
    \includegraphics[width = \textwidth]{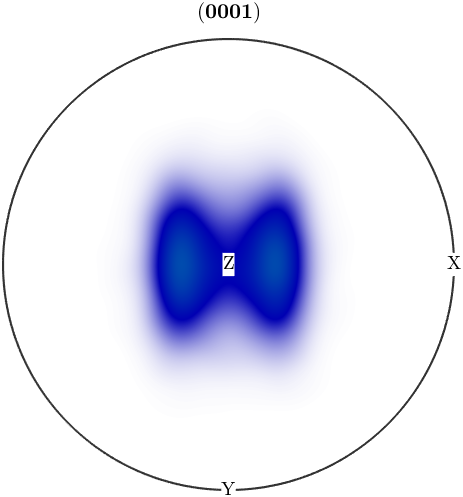}
    \subcaption{$\eps_{\mathrm{eq}}=23.3\%$}
  \end{subfigure}
  \begin{subfigure}[t]{0.24\textwidth}
    \centering
    \includegraphics[width = \textwidth]{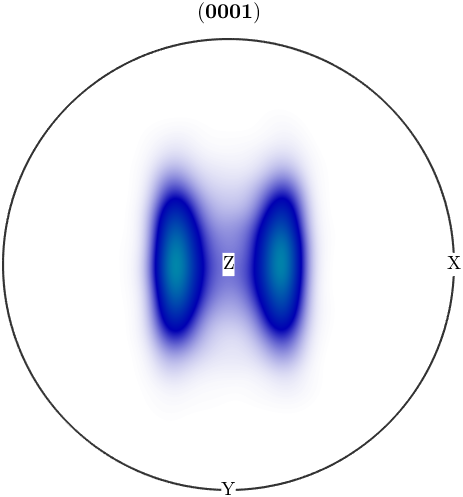}
    \subcaption{$\eps_{\mathrm{eq}}=46.7\%$}
  \end{subfigure}
  \begin{subfigure}[t]{0.24\textwidth}
    \centering
    \includegraphics[width = \textwidth]{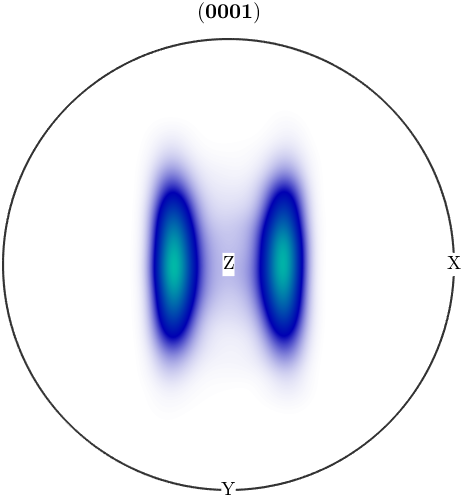}
    \subcaption{$\eps_{\mathrm{eq}}=70\%$}
  \end{subfigure}
  \end{minipage}
  \hspace*{-6pt}
  \begin{minipage}{0.01\textwidth}
    \centering
    \vspace*{-0.78cm} 
    \includegraphics[height = 4cm,trim={9.2cm 0 0 0},clip]{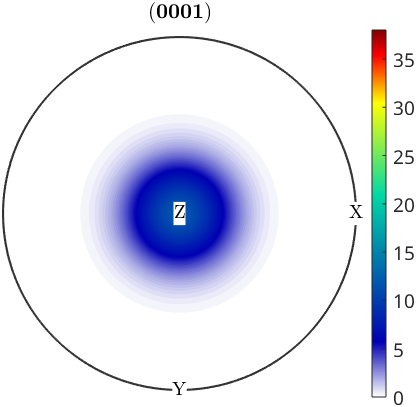}
  \end{minipage}
  \caption{Simulation of texture evolution in rolled magnesium under uniaxial tension using the particle method of \Cref{alg:ParticleMethod} with $N=180$ time steps, starting from $M = 2^{15}$ orientations drawn at random from the fibre ODF.
    Shown is the $c$-axis pole figure of the ODF reconstructed from the transported orientations by kernel density estimation.
    The deformation is parametrized by the accumulated von Mises equivalent strain $\eps_{\mathrm{eq}}$, ranging from the undeformed state up to $70\%$.
    The individual orientations are not plotted due to their large number.}\label{fig:RandomODFEvolutionMg}
\end{figure}

\paragraph{Particle Method on the Magnesium Example.}
We simulate the deformation of the magnesium example with the particle method by drawing $M = 2^{15}=32\,768$ orientations at random from the fibre ODF and performing $N=180$ small time steps.
For illustration of the simulation, snapshots of the texture evolution are shown in \Cref{fig:RandomODFEvolutionMg}.
A video of the full time evolution underlying these snapshots is available in the accompanying repository, see the Code Availability section below.

In principle, the ODF is reconstructed only at the end, from the final orientations.
In order to visualize the texture evolution, we nevertheless reconstruct it after every time step, using kernel density estimation with a de la Vall\'{e}e Poussin kernel of halfwidth $4.8^\circ$.
The halfwidth is chosen to minimize the relative $\Lp{2}$-error
\begin{equation}\label{eq:L2-error}
  \frac{\norm{f_{0}-\tilde f_{0}}_{\Lp{2}}}{\norm{f_{0}}_{\Lp{2}}}
\end{equation}
between the initial ODF $f_{0}$ and the kernel density estimate $\tilde f_{0}$ of the initial random sample.
Here,
\begin{equation*}
  \norm{f}_{\Lp{2}}^{2} = \frac1{8\pi^{2}}\int_{\SO3} f(\mat Q)^{2} \d{\mat Q}
\end{equation*}
is the squared $\Lp{2}$-norm, which for an ODF $f$ is exactly its texture index.
Note that these reconstructions do not affect the simulation itself.

\section{The Harmonic Route}\label{sec:HarmonicEulerMethod}

In contrast to particle-based methods, where the ODF is approximated by a finite set of evolving orientations, the second approach retains a continuous representation of the ODF on the orientation space $\SO3$.
To this end, both $f$ and $\vec\Omega$ are represented by harmonic expansions on $\SO3$ and only the time variable is discretized, see~\cite{Clement1979,Bunge1984,Bunge1986,Kalidindi2005}.
This allows the use of fast algorithms on $\SO3$~\cite{Bunge1982,Potts2009,Kostelec2008,Hielscher2026}.

Scalar orientation-dependent functions, such as the ODF $f$, are approximated by their harmonic series expansion
\[ f(\mat Q) \approx \sum_{\ell=0}^{L}\sum_{k,k'=-\ell}^{\ell} \fhat{\ell}{k}{k'} \WignerD{\ell}{k}{k'}(\mat Q) \]
with a prescribed bandwidth $L$, where $\WignerD{\ell}{k}{k'}\colon\SO3\to\IC$ denote the generalized spherical harmonics, normalized such that
\[ \frac{1}{8\pi^{2}}\int_{\SO3} \abs[\big]{\WignerD{\ell}{k}{k'}(\mat Q)}^{2} \d{\mat Q} = 1. \]
Such a function is thus represented and stored in terms of its harmonic coefficients $\fhat{\ell}{k}{k'}$.

But how is the rotation vector $\vec\Omega$ represented, given that, in contrast to $f$, it is a vector field on $\SO3$?
For simplicity, we assume that $\vec\Omega$ is time-independent.
Then, it is represented by the harmonic expansions of its three components, each of which is a scalar orientation-dependent function, see~\cite{Hielscher2026c}:
\[ \Omega_{i}(\mat Q) = \sum_{\ell=0}^{L}\sum_{k,k'=-\ell}^{\ell} \hat{\Omega}_{i,\ell}^{k,k'} \WignerD{\ell}{k}{k'}(\mat Q) , \qquad i=1,2,3. \]
To compute the harmonic coefficients $\hat{\Omega}_{i,\ell}^{k,k'}$, the idea is the same, whether we use the Taylor model or any other plasticity model.
We choose a sufficiently fine quadrature grid in the orientation space and apply the plasticity model to each of its orientations.
For each orientation, we obtain a rotation vector with three components.
We consider each of these components separately and expand it into its own harmonic series by means of an adjoint $\SO3$-Fourier transform, cf.~\cite{Potts2009,Hielscher2026}.
Since the rotation vector is generally nonsmooth, this harmonic approximation smooths out potentially relevant features unless the bandwidth is chosen sufficiently high.
Note that a time-dependent rotation vector could be represented in the same way, by adding time as a further variable and using a tensor-product Fourier ansatz, or by recomputing the harmonic vector field representing the rotation vector at every time step.

Applying the explicit Euler method to~\cref{eq:TransportGleichung} yields the time-discretized transport equation
\begin{equation}\label{eq:EulerMethod}
  f_{n+1} = f_{n} - h \cdot \div\big(f_{n} \cdot \vec\Omega(t_{n},\cdot)\big),
\end{equation}
with step size $h=T/N$ and time points $t_{n}=nh$. The resulting scheme on the time interval $[0,T]$ is detailed in \Cref{alg:ExplicitEulerMethod}.

\vspace{0.6cm}
\begin{algorithm}[H]
  \caption{Modeling Plastic Deformation by the Explicit Euler Method}\label{alg:ExplicitEulerMethod}
  \SetAlgoLined
  \KwInput{\begin{tabular}[t]{p{4.5cm}ll}
    $f_{0}\colon\SO3\to\IR$ & Initial ODF \\
    $\vec\Omega\colon[0,T]\times\SO3\to\IR^{3}$ & Rotation vector \\
    $N\in\IN$ & Number of time steps
  \end{tabular}
  }
  \For{$n=0$ \KwTo $N-1$}{
    $\vec G = f_{n} \cdot \vec\Omega(\tfrac{nT}{N},\cdot)$ \quad (vector field)\\
    $D = \div \vec G$  \qquad\quad\,~ (harmonic series expansion)\\
    $f_{n+1} = f_{n} - \tfrac TN \cdot D$
  }
  \KwOutput{Deformed ODF $f_{N}$}
\end{algorithm}
\vspace{0.6cm}
To understand the computations in lines~2--4, some additional background on the computation and representation of harmonic vector fields is required.
These concepts are described in detail in~\cite{Hielscher2026c}.
We refer to these results when discussing the key computational steps below.

In line~3, we determine the divergence of a harmonic vector field $\vec G$. The result is an orientation-dependent function whose harmonic representation can be computed efficiently from the harmonic coefficients of the component functions of $\vec G$, see~\cite{Hielscher2026c}.
Similarly, the scalar multiplication and addition in line~4 can be performed directly on the harmonic coefficients.

The product in line~2 is more complicated.
Since both $f_{n}$ and $\vec\Omega$ are given by their harmonic representations, the harmonic representation of their product can be computed exactly. However, its bandwidth is $\operatorname{bw}(f_{n})+\operatorname{bw}(\vec\Omega)$.
Since both the computation of the divergence and the operations in line~4 preserve the bandwidth, the bandwidth of $f_{n+1}$ would grow by $\operatorname{bw}(\vec\Omega)$ in every time step, which soon becomes computationally infeasible.
There are three ways to restrict $f_{n+1}$ back to bandwidth $L$:
\begin{itemize}
  \item We expand $f_{n+1}$ anew into a harmonic series of bandwidth $L$, evaluating it on a quadrature grid of that bandwidth.
        This is the most expensive variant, since it requires an additional pair of $\SO3$-Fourier transforms.
        The degrees above $L$ are folded back onto the lower ones (aliasing), so that the retained coefficients are altered.
  \item We cut off the harmonic coefficients of degree larger than $L$. This corresponds to a convolution with the \emph{Dirichlet kernel}.
        It preserves the mean value of the ODF, but the Dirichlet kernel itself takes negative values, so that repeated truncation may produce ringing artifacts and negative ODF values that accumulate over the time steps.
  \item We convolve with a \emph{de la Vall\'{e}e Poussin kernel} instead.
        This preserves the mean value and the non-negativity of the ODF, but it also smooths the ODF by damping the higher degrees more strongly, and thereby lowers the maximum and the texture index of the ODF systematically.
\end{itemize}
Besides the time discretization, band-limitation of $f_{0}$, of $\vec\Omega$ and of every iterate is the only source of error introduced by the harmonic route.
The number of time steps $N$ must balance the time discretization error against the accumulation of the truncation error introduced by restricting the bandwidth at each time step.

In general, we avoid smoothing during the time stepping and restrict every time step by truncation, i.e.\ with the Dirichlet kernel, as in \Cref{sec:OlivineExample}.
If the truncation causes oscillations in the solution, the simulation should be repeated with a higher bandwidth $L$.
If needed, the final ODF can additionally be smoothed by a convolution with a de la Vall\'{e}e Poussin kernel.
In contrast to the third variant above, the ODF is then smoothed only once instead of in each of the $N$ time steps.

Note that the entire time stepping is carried out on harmonic coefficients, and in contrast to the particle method, no density estimation is needed at any stage to reconstruct the ODF from an orientation set.
Since every iterate is band-limited, the harmonic route can itself be read as a discrete method on a fixed quadrature grid, with the $\SO3$-Fourier transform acting as an exact reconstruction, from the values on the grid to the continuous ODF.

\paragraph{Harmonic Route for the Magnesium Example.}
We return to the magnesium example from \Cref{sec:MagnesiumExample} and simulate its deformation using the explicit Euler method with $N=180$ time steps.
Here, the rotation vector is again computed from the classical Taylor model and it is represented by a harmonic vector field of bandwidth $48$, cf.~\cite{Hielscher2026c}.

\begin{figure}[H]
  \centering
  \captionsetup[subfigure]{justification = raggedright}
  \setlength{\figImgW}{0.22\textwidth}%
  \setlength{\figImgH}{1.07343\figImgW}
  \setlength{\figBarH}{\dimexpr 1.91750\figImgH+1pt+0.6em\relax}
  \setlength{\figBarH}{1.01193\figBarH}
  \begin{minipage}[t]{0.04\textwidth}
    \centering
    \rotatebox{90}{\parbox{\figImgH}{\centering\small $L=48$}}\\[0.6em]
    \rotatebox{90}{\parbox{\figImgH}{\centering\small $L=96$ with smoothing}}
  \end{minipage}\hfill
  \begin{subfigure}[t]{\figImgW}
    \centering
    \includegraphics[width = \textwidth]{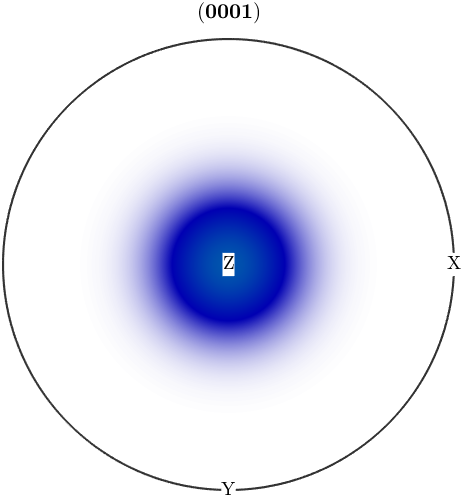}\\[0.6em]
    \includegraphics[width = \textwidth]{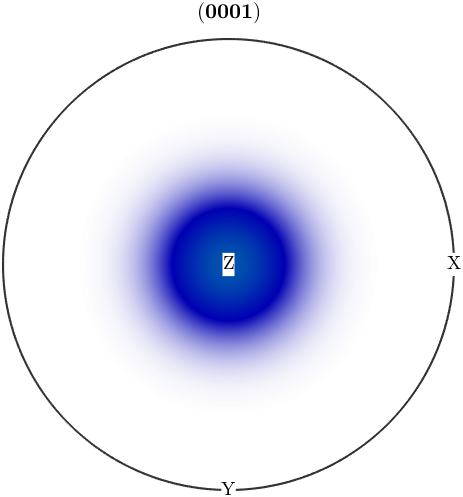}
    \subcaption{initial ODF, \mbox{$\eps_{\mathrm{eq}}=0$}}\label{fig:InitialODFMg}
  \end{subfigure}\hfill
  \begin{subfigure}[t]{\figImgW}
    \centering
    \includegraphics[width = \textwidth]{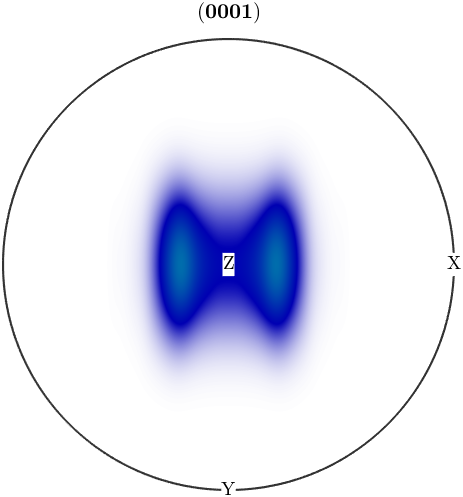}\\[0.6em]
    \includegraphics[width = \textwidth]{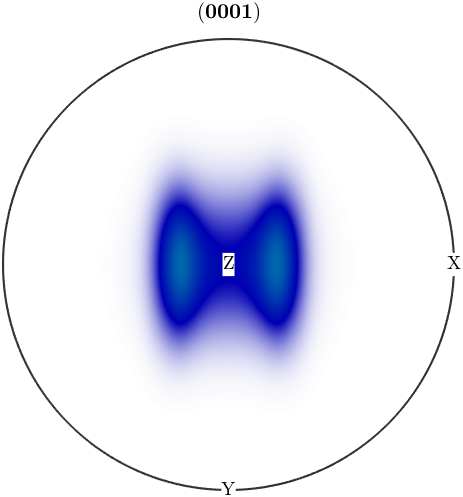}
    \subcaption{$\eps_{\mathrm{eq}}=23.3\%$}
  \end{subfigure}\hfill
  \begin{subfigure}[t]{\figImgW}
    \centering
    \includegraphics[width = \textwidth]{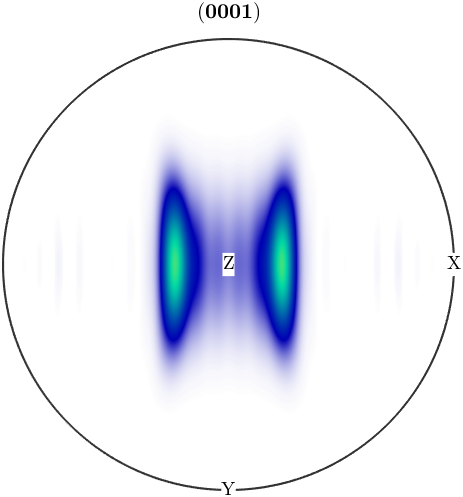}\\[0.6em]
    \includegraphics[width = \textwidth]{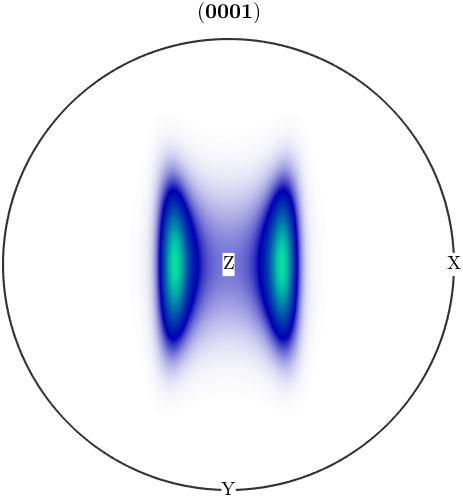}
    \subcaption{$\eps_{\mathrm{eq}}=46.7\%$}
  \end{subfigure}\hfill
  \begin{subfigure}[t]{\figImgW}
    \centering
    \includegraphics[width = \textwidth]{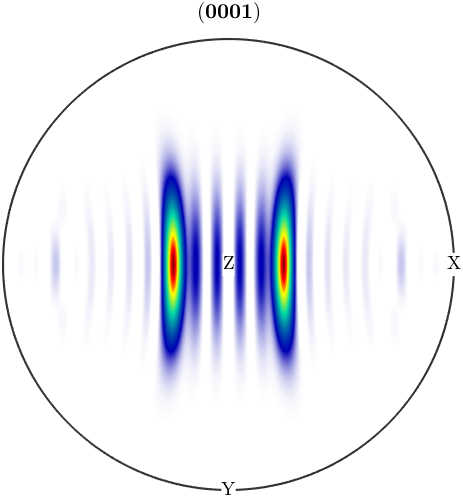}\\[0.6em]
    \includegraphics[width = \textwidth]{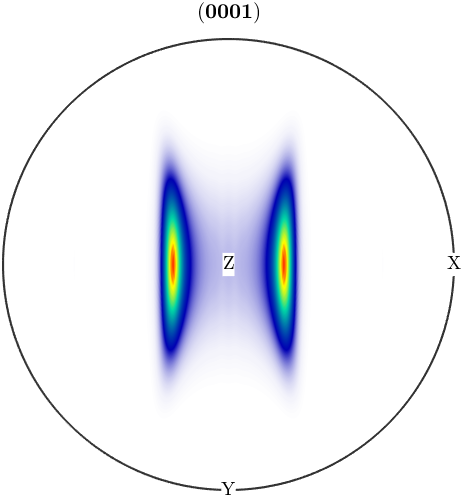}
    \subcaption{$\eps_{\mathrm{eq}}=70\%$}\label{fig:HarmonicMgEvolutionSolution}
  \end{subfigure}\hfill
  \begin{minipage}[t]{0.03\textwidth}
    \raisebox{\dimexpr 0.92354\figImgH-\figBarH\relax}{\includegraphics[height = \figBarH,trim={8.3in 0 0 0.29in},clip]{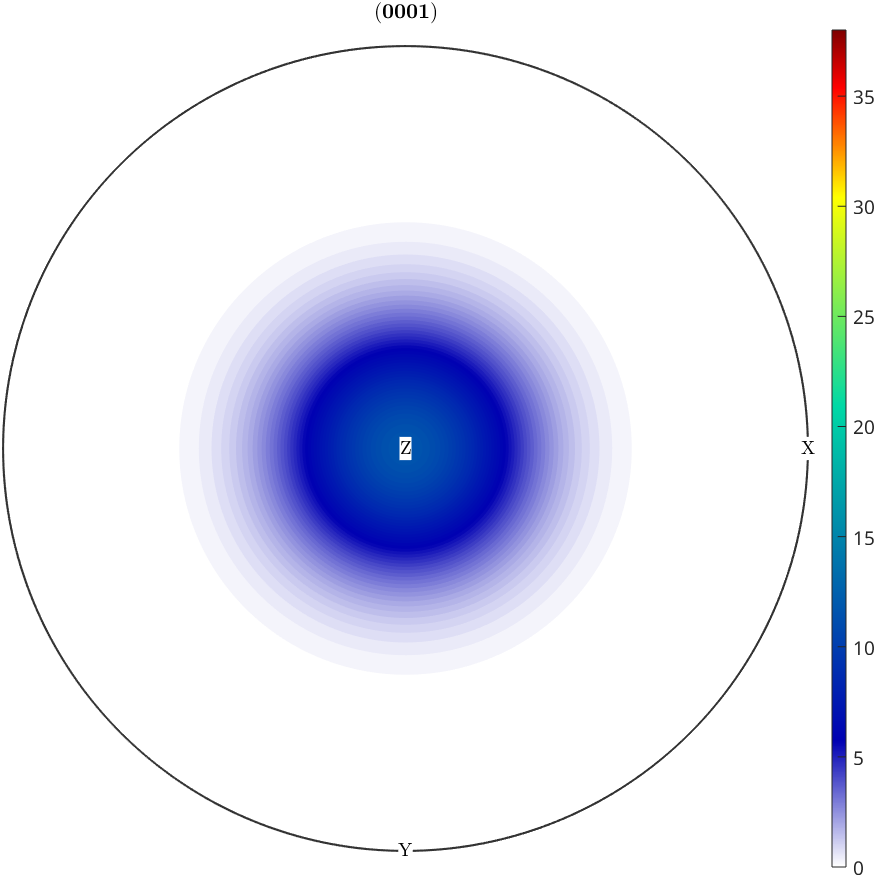}}
  \end{minipage}
  \caption{Simulation of texture evolution in rolled magnesium under uniaxial tension using the explicit Euler method of \Cref{alg:ExplicitEulerMethod} over 180 time steps.
    In the first row, the ODF is truncated to bandwidth $L=48$ in every step, while in the second row it is truncated to $L=96$, and the snapshots are smoothed after the simulation, only for plotting.
    The figure shows the $c$-axis pole figures during the evolution of the ODF.
    The deformation is parametrized by the accumulated von Mises equivalent strain $\eps_{\mathrm{eq}}$, ranging from the undeformed state up to $70\%$.}\label{fig:HarmonicODFEvolutionMg}
\end{figure}

We illustrate the texture evolution by snapshots in \Cref{fig:HarmonicODFEvolutionMg}.
In the first row, we compute with bandwidth $L=48$, i.e.\ in every Euler step the iterate is truncated to bandwidth $L=48$.
This leads visibly to oscillations around the texture components, i.e.\ to the ringing artifacts of the Dirichlet kernel discussed above.
They grow with increasing deformation, since the texture becomes sharper, and a sharper texture requires higher harmonic degrees, which are exactly those discarded by the truncation.
Hence, following the recommendation above, we repeat the simulation with bandwidth $L=96$, and smooth each snapshot once, after the time stepping, by a sharp de la Vall\'{e}e Poussin kernel of halfwidth $1.5^{\circ}$ before it is plotted.
The results are displayed in the second row.
In comparison, the particle method yields a considerably weaker ODF (\Cref{fig:RandomODFEvolutionMg}), caused by the stronger smoothing of the kernel density estimation.
A video of the full time evolution underlying these snapshots is available in the accompanying repository, see the Code Availability section below.

\section{Optimal Orientation Sampling}\label{sec:Compactification}

One major disadvantage of the harmonic route lies in the fact that the Fourier coefficients of the typically discontinuous vector field representing the rotation vector decay very slowly.
Hence, a high bandwidth is required to keep the truncation error under control.
Moreover, the computations become very expensive when the strain rate varies in time.
The particle method, however, is also not ideal, as a very large number of orientations is required to keep the discretization error sufficiently small, and each of these orientations has to be transported through the texture evolution on its own.
This raises the questions of whether a smaller set of suitably distributed orientations (possibly with corresponding volume fractions) can represent the ODF equally well and how the quality of this representation can be quantified.
Such a set of weighted orientations could then be used in the particle method.

This orientation-selection procedure is often referred to as \emph{compactification}~\cite{Knezevic2015,Knezevic2024} or \emph{optimal sampling}~\cite{Graef2012,Graef2013,Schaeben2016}. For further literature, cf.~\cite{Schaeben2016,Biswas2020}.

Although we formulate the method in the following in terms of an ODF, the same construction can be extended to any orientation-dependent function, i.e.\ we can compute an optimal set of weighted orientations also for non-probability-density functions.
To this end, an arbitrary function can be shifted and rescaled to a density function, which is non-negative and has unit mean. After computing the optimal sample, this transformation is reversed by adjusting the computed volume fractions.


\subsection{What Makes a Weighted Orientation Set Representative}
A central purpose of a discrete orientation set is to approximate averages of orientation-dependent quantities over the polycrystal.
Let $p\colon\SO3\to\IR$ denote an orientation-dependent single-crystal quantity, for instance a Taylor or Schmid factor or a component of the elastic stiffness or thermal expansion tensor.
Its ODF-weighted average
\begin{equation}\label{eq:PropertyAverage}
  \tilde p = \frac{1}{8\pi^{2}} \int_{\SO3} p(\mat Q) \, f(\mat Q) \d{\mat Q},
  \qquad\text{is approximated by}\qquad
  \tilde p \approx \sum_{m=1}^{M} \omega_{m} \, p(\mat R_{m}),
\end{equation}
where $f\colon\SO3\to\IR_{+}$ denotes the ODF and $\omega_{m}$ is the volume fraction assigned to the orientation $\mat R_{m}$.
The unknowns of the sampling problem are therefore not only the orientations $\mathcal R_{M} = \set{\mat R_{1},\dots,\mat R_{M}}{}$, but also the weights $\omega = (\omega_{1},\dots,\omega_{M})$.
Being volume fractions, they are confined to the probability simplex,
\begin{equation}\label{eq:Simplex}
  \omega_{m}\geq0, \qquad \sum_{m=1}^{M}\omega_{m}=1 ,
\end{equation}
and the equal-weight choice $\omega_{m}=\tfrac1M$ used for a random draw is one particular point in this simplex.

The pair $(\mathcal R_{M},\omega)$ deserves to be called representative if~\eqref{eq:PropertyAverage} is accurate not for one particular property $p$, but for all properties one might want to evaluate later.
Since the property is not known when the sample is generated, we ask for accuracy for every property that is not too oscillatory in orientation space, represented here by functions $p$ whose harmonic expansion stops at degree $L$.
The bandwidth $L$ thus plays the role of an orientation resolution: the orientation set is required to reproduce the texture down to the angular scale that degree $L$ resolves, but not below it.

Minimizing the worst-case error over all such properties leads to a quadrature problem: $(\mathcal R_{M},\omega)$ is a good sample of $f$ exactly when the weighted rule $\sum_{m}\omega_{m}p(\mat R_{m})$ integrates every $L$-band-limited $p$ against $f$ accurately.
Expressing this worst-case error in the harmonic domain, cf.~\cite{Graef2012}, gives a completely explicit objective function,
\begin{equation}\label{eq:MiniFunctionalE}
  \mathcal{E}(\mathcal R_{M},\omega) = \sum_{\ell=1}^{L}\sum_{k,k'=-\ell}^{\ell} \lambda_{\ell} \abs*{ \sum_{m=1}^{M} \omega_{m} \conj{\WignerD{\ell}{k}{k'}(\mat R_{m})} - \fhat{\ell}{k}{k'} }^{2},
\end{equation}
which compares the harmonic coefficients $\sum_{m}\omega_{m}\conj{\WignerD{\ell}{k}{k'}(\mat R_{m})}$ of the weighted orientation set with the harmonic coefficients $\fhat{\ell}{k}{k'}$ of the ODF, degree by degree.
The pair $(\mathcal R_{M},\omega)$ is optimal when~\eqref{eq:MiniFunctionalE} is minimal subject to~\eqref{eq:Simplex}.
This minimization problem can be solved by alternately optimizing the weights and the orientations, as described in \Cref{alg:OptimalSampling}.
For the algorithmic details on the minimization of this functional, we refer to \Cref{sec:ComputeOptimalSample}.

It remains to choose the coefficients $\lambda_{1},\dots,\lambda_{L}$ in~\eqref{eq:MiniFunctionalE}, which are the Fourier coefficients of a corresponding rotational kernel.
Different choices recover several methods from the literature.
\begin{itemize}
  \item Uniform weights $\lambda_{\ell}\equiv1$, corresponding to the Dirichlet kernel, recover the compactification criterion of Knezevic~\cite{Knezevic2015,Knezevic2024,Eghtesad2018}.
  \item Gräf~\cite{Graef2012,Graef2013,Dick2023} proposes the decaying weights
        \begin{equation}\label{eq:DiscrKernel}
          \lambda_{\ell} = \frac{16\sqrt{2}}{\pi\,(2\ell-1)(2\ell+1)^{2}(2\ell+3)}, \qquad \ell\geq1,
        \end{equation}
        corresponding to the distance kernel $K(\mat Q_{1},\mat Q_{2})=-\norm{\mat Q_{1}-\mat Q_{2}}$ on $\SO3$.
        Here, the resulting functional is, up to the factor $2\sqrt2\pi$, the square of the so-called $\Lp{2}$-discrepancy $\disc_{2}$, truncated at degree $L$.
\end{itemize}
In the \hyperref[sec:WhyDiscrepancy]{Appendix}, we explain the geometric motivation of the distance kernel and the discrepancy.
We also explain why the distance kernel is preferable to uniform weights and why we therefore use it for computing the optimal sample in the remainder of this work.

A slightly different approach, originating from applications to kernel density estimation, was introduced by Schaeben et al.~\cite{Schaeben2016}.


\subsection{How to Compute the Optimal Sample}\label{sec:ComputeOptimalSample}

In general, the two sets of unknowns in the functional $\mathcal E$, the weights and the orientations, are optimized alternately step by step, each while the other is kept fixed.

The weights are optimized while keeping the orientations fixed.
In this case, $\mathcal E$ becomes a convex quadratic function of the weights, resulting in a least-squares problem on the simplex~\eqref{eq:Simplex}, which is a standard constrained optimization problem.

The more complicated case is to optimize the orientations while keeping the weights fixed.
Here, $\mathcal E$ is a function of the $M$ orientations $\mat R_1,\dots,\mat R_M$.
To determine how each orientation should move, we keep all other orientations fixed and compute the gradient $\nabla^{\mat R_m}\mathcal E$ with respect to the orientation $\mat R_m$.
This is a derivative with respect to an orientation-valued variable.
Its negative points in the direction in which $\mat R_m$ has to be rotated to decrease $\mathcal E$ fastest.
Hence, the orientations are moved along geodesics in orientation space in this direction,
\begin{equation}\label{eq:OrientationStep}
  \mat R_{m}^{\mathrm{new}} = \exp_{\mat R_{m}}\braces[\big]{s\,\vec d_{m}}, \qquad m=1,\dots,M,
\end{equation}
where $s\geq0$ is a step size determined by Armijo backtracking and $\vec d_{m} = -\nabla^{\mat R_m}\mathcal E(\mathcal R_{M},\omega)$, see~\cite{Graef2012,Graef2013,Knezevic2024,Hielscher2026b}.
This steepest-descent direction is, however, not the most efficient one.
Quasi-Newton-type search directions~\cite{Nocedal1980,Liu1989} are also implemented in \texttt{MTEX}~7.2.0 and converge considerably faster by taking the curvature of $\mathcal E$ into account.

Intuitively, this orientation-update step acts as a repulsion-attraction flow: orientations move away from regions that carry too much sample mass and towards regions where the ODF requires more mass.

This leaves two questions open, which we answer in turn.

\paragraph{What is the gradient of an orientation-dependent function?}
At every orientation, the gradient of $\mathcal E$ is a rotation vector that points in the direction of steepest ascent.
As a function of the orientation, the gradient is therefore an orientation-dependent vector field.
If an orientation-dependent function is given by its harmonic series, its gradient is a harmonic vector field whose coefficients can be computed efficiently from those of the original function.
This harmonic vector field calculus is introduced and explained in detail in~\cite{Hielscher2026c}.

\paragraph{How to compute the derivatives of $\mathcal E$?}
The crucial observation is that both derivatives, with respect to the weights and to the orientations, come from one and the same orientation-dependent function $C\colon\SO3\to\IR$.
A direct calculation shows
\begin{equation*}
  \frac{\partial\mathcal E(\mathcal R_{M},\omega)}{\partial\omega_{m}} = 2\,C(\mat R_{m}),
  \qquad
  \nabla^{\mat R_{m}}\mathcal E(\mathcal R_{M},\omega) = 2\,\omega_{m}\, \nabla C(\mat R_{m}),
\end{equation*}
where
\begin{equation*}
  C(\mat Q) = \sum_{\ell=1}^{L}\sum_{k,k'=-\ell}^{\ell} \lambda_{\ell} \left(\sum_{j=1}^{M}\omega_{j}\conj{\WignerD{\ell}{k}{k'}(\mat R_{j})} - \fhat{\ell}{k}{k'}\right) \WignerD{\ell}{k}{k'}(\mat Q)
\end{equation*}
is the residual function, i.e.\ the difference between sample and ODF, smoothed by the distance kernel from \cref{eq:DiscrKernel}.

The harmonic coefficients of $C$ are the residuals in \cref{eq:MiniFunctionalE} scaled by $\lambda_{\ell}$.
They are therefore obtained from the current sample by one adjoint $\SO3$-Fourier transform (the inner sum over $j$), see~\cite{Potts2009,Kostelec2008,Hielscher2026,Risbo1996}, followed by subtraction of the ODF coefficients and multiplication by $\lambda_{\ell}$.

The gradient $\nabla C$ can then be computed efficiently in the frequency domain, using the harmonic coefficient formulas of~\cite{Hielscher2026c}. Subsequently, the obtained harmonic vector field is evaluated efficiently at the $M$ points $\mat R_{1},\dots,\mat R_{M}$ by computing $\SO3$-Fourier transforms of its three component functions.
This is the key advantage of the harmonic vector field calculus: no numerical differentiation is required, and each iteration in the optimal sampling procedure costs a fixed number of fast transforms rather than $M$ separate gradient evaluations.
The overall procedure is summarized in \Cref{alg:OptimalSampling} as it is implemented in \texttt{MTEX}~7.2.0.

\let\oldnl\nl
\newcommand{\nonl}{\renewcommand{\nl}{\let\nl\oldnl}}
\newcommand{\algItem}[2]{\makebox[2.2em][l]{#1}\parbox[t]{\dimexpr\hsize-2.2em\relax}{\raggedright#2}}
\vspace{0.6cm}
\begin{algorithm}[H]
  \setstretch{1.15}
  \DontPrintSemicolon
  \caption{Optimal Sampling of an ODF}\label{alg:OptimalSampling}
  \SetAlgoLined
  \KwInput{\begin{tabular}[t]{p{4cm}ll}
    $f\colon\SO3\to\IR$ & ODF \\
    $M\in\IN$ & Number of representative orientations \\
    $L\in\IN$ & Harmonic bandwidth (orientation resolution) \\
    $N\in\IN$ & Number of iterations
  \end{tabular}
  }
  Initialize $\mathcal R_{M}=\set{\mat R_{1},\dots,\mat R_{M}}{}$, e.g.\ by random sampling from $f$, and set $\omega_{m}=\tfrac1M$. \\
  \For{$n=0$ \KwTo $N-1$}{
    \textbf{Weight step.} Decrease the convex least-squares functional $\omega\mapsto\mathcal E(\mathcal R_{M},\omega)$, subject\\
    \nonl\Indentp{19pt} to the simplex constraints~\eqref{eq:Simplex}.\\
    \nonl\Indentp{-19pt}\textbf{Orientation step.}\\
    \algItem{(i)}{Compute the harmonic coefficients $\widehat C_{\ell}^{k,k'}$ of the residual function $C$ by an adjoint $\SO3$-Fourier transform.}\\
    \algItem{(ii)}{Compute the gradient field $\nabla C$ in the frequency domain (see~\cite{Hielscher2026c}) and evaluate it at $\mathcal R_{M}$ by $\SO3$-Fourier transforms.}\\
    \algItem{(iii)}{Determine search directions $\vec d_{m}$ for $m=1,\dots,M$ from the gradients $2\,\omega_{m}\nabla C(\mat R_{m})$.}\\
    \algItem{(iv)}{Determine a step size $s\geq0$ by Armijo backtracking and update
            \[ \mat R_{m} \leftarrow \exp_{\mat R_{m}}\braces*{ s\,\vec d_{m} }, \qquad \text{for } m=1,\dots,M. \]\vspace*{-10pt}}
  }
  \KwOutput{Representative orientations $\mat R_{1},\dots,\mat R_{M}$ with volume fractions $\omega_{1},\dots,\omega_{M}$}
\end{algorithm}
\vspace{0.6cm}


\pgfplotsset{
  meanRandStyle/.style = {blue, thick, mark = none,
    mark size = 2.5pt, mark options = {solid, draw = randblue, fill = randblue}},
  optStyle/.style = {optred, thick, mark = *, mark size = 2.2pt,
    mark options = {solid, draw = optred, fill = optred}},
  optWeightStyle/.style = {optgreen, thick, mark = square*, mark size = 2.2pt,
    mark options = {solid, draw = optgreen, fill = optgreen}},
}

\newcommand{\weightHistogram}[3]{%
  \IfDataExists[1]{#2}{%
  \begin{tikzpicture}
    \begin{axis}[
      width = 1.18\textwidth, height = 1.18\textwidth,
      xlabel = {#3$\cdot\omega_{m}$},
      xlabel style = {font = \scriptsize},
      ymin = 0,
      x tick label style = {font = \scriptsize},
      y tick label style = {font = \scriptsize},
      grid = major, grid style = {gray!25},
      axis on top,
      #1,
      extra x ticks = {1},
      extra x tick style = {grid = major, grid style = {black, dashed, thick}, xticklabel = \empty, tick style = {draw = none} }
      ]
      \addplot[hist = {bins = 20}, draw = optgreen, fill = optgreen!25, thin,
      forget plot] table[y expr = {#3*\thisrowno{0}}, header = false]{#2};
    \end{axis}
  \end{tikzpicture}}%
}

\subsection{Examples for Optimal Sampling}\label{sec:ExamplesOptimalSampling}

We now apply \Cref{alg:OptimalSampling} to three examples: first we return to the basal fibre texture of the magnesium example from \Cref{sec:MagnesiumExample}, then we turn to a measured quartzite texture, and finally, since point sets on the sphere are much easier to inspect visually, to a measured quartz pole figure.

\subsubsection{Optimal Sample of the Magnesium Texture}\label{sec:MagnesiumSamplingExample}

Since a fibre texture can be viewed as a tube running through the orientation space, a representative orientation set should be distributed evenly along the fibre and with a density that reflects the ODF.
Any clustering or gap is immediately visible.

\begin{figure}[H]
  \centering
  \begin{subfigure}[t]{0.32\textwidth}
    \centering
    \includegraphics[width = \textwidth]{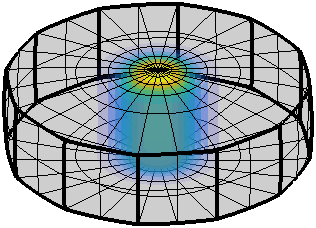}
    \subcaption{the fibre ODF $f$}\label{fig:MgODF}
  \end{subfigure}
  \hfill
  \begin{subfigure}[t]{0.32\textwidth}
    \centering
    \includegraphics[width = \textwidth]{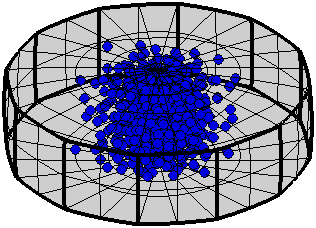}
    \subcaption{$512$ orientations with equal weights}\label{fig:MgOptimalSample}
  \end{subfigure}
  \hfill
  \begin{subfigure}[t]{0.32\textwidth}
    \centering
    \includegraphics[width = \textwidth]{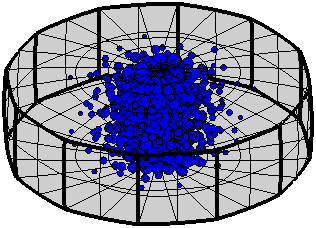}
    \subcaption{$512$ orientations with optimized volume fractions}\label{fig:MgOptimalSampleWeights}
  \end{subfigure}\\[0.6em]
  \begin{subfigure}[t]{0.32\textwidth}
    \centering
    \weightHistogram{width = 1.2\textwidth, height = 0.9\textwidth,xmin = 0, xmax = 2.5, xtick = {0,0.5,1,1.5,2,2.5}}%
    {Matlab/OptimalSampling_Magnesium/optimizedWeights_hist.txt}{512}
    \subcaption{distribution of the optimized volume fractions from \subref{fig:MgOptimalSampleWeights}}\label{fig:MgWeightHistogram}
  \end{subfigure}
  \hfill
  \begin{subfigure}[t]{0.32\textwidth}
    \centering
    \includegraphics[width = \textwidth]{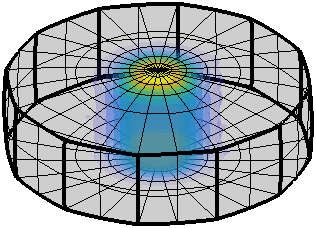}
    \subcaption{ODF reconstructed from \subref{fig:MgOptimalSample}}\label{fig:MgReconstruction}
  \end{subfigure}
  \hfill
  \begin{subfigure}[t]{0.32\textwidth}
    \centering
    \includegraphics[width = \textwidth]{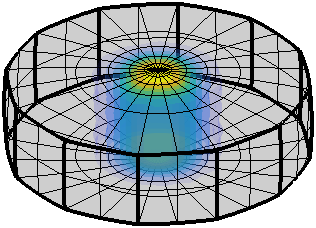}
    \subcaption{ODF reconstructed from \subref{fig:MgOptimalSampleWeights}}\label{fig:MgWeightsReconstruction}
  \end{subfigure}
  \caption{Optimal samples of $512$ orientations for a basal fibre ODF of magnesium and the ODFs reconstructed from these samples by kernel density estimation.
    In~\subref{fig:MgOptimalSampleWeights}, the area of a marker is proportional to its volume fraction.
    In~\subref{fig:MgWeightHistogram}, the volume fractions are given in units of the equal weight $\frac1{512}$, which is marked by the dashed line.
    The orientation space is represented by three-dimensional axis-angle plots, restricted to the fundamental sector of hexagonal crystal symmetry. 
  }\label{fig:MgSampling}
\end{figure}

\Cref{fig:MgOptimalSample,fig:MgOptimalSampleWeights} show the optimal samples of $M=512$ orientations computed by \Cref{alg:OptimalSampling} at bandwidth $L=48$, using either equal weights $\omega_m=\tfrac1{512}$ or optimized volume fractions, represented by the dot sizes.
In both cases the orientations trace the shape of the density: they condense where the ODF is strong and thin out towards the weakly populated regions, without the voids and clusters of a random draw.
The optimized volume fractions themselves are shown in \Cref{fig:MgWeightHistogram}.
They deviate from the equal weight $\tfrac1M$ by factors between $0.31$ and $2.02$.

\Cref{fig:MgReconstruction,fig:MgWeightsReconstruction} show the ODFs reconstructed from the two samples by kernel density estimation with a de la Vall\'{e}e Poussin kernel of halfwidth $5.8^\circ$ and $5.3^\circ$, respectively.
As in \Cref{sec:ParticleMethod}, the halfwidth is chosen to minimize the relative $\Lp{2}$-error (\cref{eq:L2-error}) to $f$.
Both reconstructions closely resemble the original fibre ODF in \Cref{fig:MgODF}.

We measure the quality of the samples by the $\Lp{2}$-discrepancy, the quantity that the optimal samples minimize.
It compares a sample directly with the ODF, without a reconstruction and hence without a smoothing parameter, which makes it particularly convenient as an error measure, see the \hyperref[sec:WhyDiscrepancy]{Appendix}.
More precisely, \Cref{fig:MgSamplingErrorL} shows the value of the minimized functional~\eqref{eq:MiniFunctionalE}, i.e.\ the discrepancy truncated at the bandwidth $L=48$, and \Cref{fig:MgSamplingError2L} the full discrepancy.
In both plots, we compare the discrepancies of both optimal sampling strategies with those of random samples drawn from the ODF, using $100$ random draws for each sample size.

\IfFileExists{Matlab/OptimalSampling_Magnesium/SamplingErrorOptimal.txt}{\pgfplotstableread[col sep = tab]{Matlab/OptimalSampling_Magnesium/SamplingErrorOptimal.txt}\mgoptdata}{}
\IfFileExists{Matlab/OptimalSampling_Magnesium/SamplingErrorRandom.txt}{\pgfplotstableread[col sep = tab]{Matlab/OptimalSampling_Magnesium/SamplingErrorRandom.txt}\mgranddata}{}

\NewDocumentCommand{\IfMgDiscrLExists}{+m}{%
  \pgfplotstablegetcolsof{\mgoptdata}%
  \ifnum\pgfplotsretval<5\relax
    \missingfile[0.75]{Matlab/OptimalSampling_Magnesium/SamplingErrorOptimal.txt: DiscrLOpt}%
  \else #1\fi}

\begin{figure}[H]
  \centering
  \begin{subfigure}[t]{0.48\textwidth}
    \IfDataExists[0.8]{Matlab/OptimalSampling_Magnesium/SamplingErrorRandom.txt}{\IfDataExists[0.8]{Matlab/OptimalSampling_Magnesium/SamplingErrorOptimal.txt}{\IfMgDiscrLExists{%
    \begin{tikzpicture}
      \begin{semilogyaxis}[
        width = \textwidth, height = 0.75\textwidth,
        x tick label style = {font = \small},
        y tick label style = {font = \small},
        yminorticks = false,
        grid = major, grid style = {gray!25},
        boxplot/draw direction = y,
        boxplot/every box/.style = {draw = boxblue, fill = boxblueLight, fill opacity = 1, thin},
        boxplot/every median/.style = {draw = boxblue, semithick},
        boxplot/every whisker/.style = {draw = black, semithick},
        xlabel = {Number of orientations $M$},
        xmin = 2.5, xmax = 20.5,
        xtick = {3,7,11,15,19},
        xticklabels = {$2^{3}$,$2^{7}$,$2^{11}$,$2^{15}$,$2^{19}$},
        minor xtick = {4,5,6,8,9,10,12,13,14,16,17,18,20},
        ylabel = {Truncated discrepancy},
        legend columns = 3,
        legend style = {at = {(1,1.2)}, anchor = south, /tikz/every even column/.append style = {column sep = 10pt}},
        legend cell align = left,
        ]
        \addlegendimage{randBoxLegend}
        \addlegendentry{random sampling}
        \addplot[meanRandStyle, forget plot] table[x expr = {log2(\thisrow{NumPoints})}, y = DiscrLMeanRand]{\mgranddata};

        \addplot[optStyle] table[x expr = {log2(\thisrow{NumPoints})}, y = DiscrLOpt]{\mgoptdata};
        \addlegendentry{optimal sampling}

        \addplot[optWeightStyle] table[x expr = {log2(\thisrow{NumPoints})}, y = DiscrLOptWeights]{\mgoptdata};
        \addlegendentry{optimal sampling with volume fractions}

        \randomBoxplots[log2(\boxnumpoints)]{DiscrL}{\mgranddata}{17}
      \end{semilogyaxis}
    \end{tikzpicture}}}}
    \subcaption{discrepancy truncated at degree $L=48$, as minimized by~\cref{eq:MiniFunctionalE}}\label{fig:MgSamplingErrorL}
  \end{subfigure}
  \hfill
  \begin{subfigure}[t]{0.48\textwidth}
    \IfDataExists[0.8]{Matlab/OptimalSampling_Magnesium/SamplingErrorRandom.txt}{\IfDataExists[0.8]{Matlab/OptimalSampling_Magnesium/SamplingErrorOptimal.txt}{%
    \begin{tikzpicture}
      \begin{semilogyaxis}[
        width = \textwidth, height = 0.75\textwidth,
        x tick label style = {font = \small},
        y tick label style = {font = \small},
        yminorticks = false,
        grid = major, grid style = {gray!25},
        boxplot/draw direction = y,
        boxplot/every box/.style = {draw = boxblue, fill = boxblueLight, fill opacity = 1, thin},
        boxplot/every median/.style = {draw = boxblue, semithick},
        boxplot/every whisker/.style = {draw = black, semithick},
        xlabel = {Number of orientations $M$},
        xmin = 2.5, xmax = 20.5,
        xtick = {3,7,11,15,19},
        xticklabels = {$2^{3}$,$2^{7}$,$2^{11}$,$2^{15}$,$2^{19}$},
        minor xtick = {4,5,6,8,9,10,12,13,14,16,17,18,20},
        ylabel = {Discrepancy},
        ]
        \addplot[meanRandStyle] table[x expr = {log2(\thisrow{NumPoints})}, y = DiscrMeanRand]{\mgranddata};

        \addplot[optStyle] table[x expr = {log2(\thisrow{NumPoints})}, y = DiscrOpt]{\mgoptdata};

        \addplot[optWeightStyle] table[x expr = {log2(\thisrow{NumPoints})}, y = DiscrOptWeights]{\mgoptdata};

        \randomBoxplots[log2(\boxnumpoints)]{Discr}{\mgranddata}{17}
      \end{semilogyaxis}
    \end{tikzpicture}}}
    \subcaption{full discrepancy}\label{fig:MgSamplingError2L}
  \end{subfigure}
  \caption{Discrepancy error between the initial fibre ODF of \Cref{fig:MgSampling} and orientation sets sampled from it using the three different sampling strategies.
    The discrepancy is measured \subref{fig:MgSamplingErrorL} up to the bandwidth $L=48$ of \Cref{alg:OptimalSampling} and \subref{fig:MgSamplingError2L} in full.
    The boxplots show the distribution of the error over $100$ random draws for each sample size, while the blue curve shows the corresponding mean.}\label{fig:MgSamplingError}
\end{figure}

For small $M$, the optimal samples behave alike in both plots.
From about $M=2^{9}$ on, however, the full discrepancy decreases more slowly than the optimized value, as it is then dominated by the degrees above $L$, which are not controlled by \Cref{alg:OptimalSampling}.
Larger samples therefore call for a larger bandwidth $L$.

Nevertheless, the discrepancy of the optimal samples decreases considerably faster than that of the random samples.
On average, a random sample needs more than ten times as many orientations to reach the discrepancy of an optimal sample, and this factor grows with $M$.

\subsubsection{A Measured Quartzite Texture}\label{sec:DubnaExample}

\begin{figure}[H]
  \centering
  \begin{subfigure}[t]{0.32\textwidth}
    \centering
    \includegraphics[width = \textwidth]{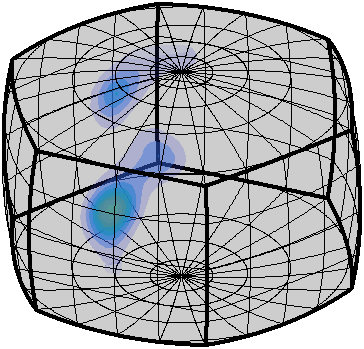}
    \subcaption{the Dubna ODF $f$}\label{fig:DubnaODF}
  \end{subfigure}
  \hfill
  \begin{subfigure}[t]{0.32\textwidth}
    \centering
    \includegraphics[width = \textwidth]{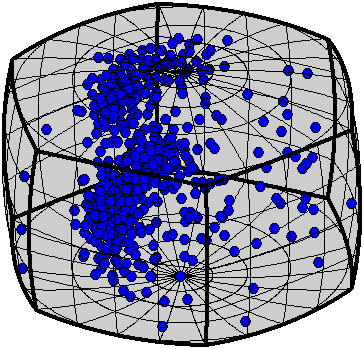}
    \subcaption{$512$ orientations with equal weights}\label{fig:DubnaOptimalSample}
  \end{subfigure}
  \hfill
  \begin{subfigure}[t]{0.32\textwidth}
    \centering
    \includegraphics[width = \textwidth]{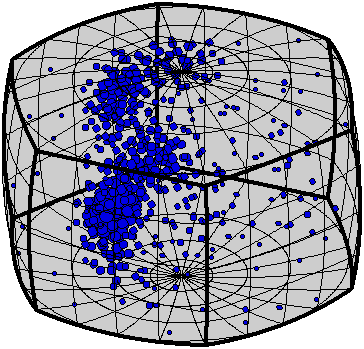}
    \subcaption{$512$ orientations with optimized volume fractions}\label{fig:DubnaOptimalSampleWeights}
  \end{subfigure}\\[0.6em]
  \begin{subfigure}[t]{0.32\textwidth}
    \centering
    \weightHistogram{xmin = 0.5,xmax = 3, height=1.1\textwidth, xtick = {0.5,1,1.5,2,2.5,3}}%
    {Matlab/OptimalSampling_Dubna/optimizedWeights_hist.txt}{512}
    \subcaption{distribution of the optimized volume fractions from \subref{fig:DubnaOptimalSampleWeights}}\label{fig:DubnaWeightHistogram}
  \end{subfigure}
  \hfill
  \begin{subfigure}[t]{0.32\textwidth}
    \centering
    \includegraphics[width = \textwidth]{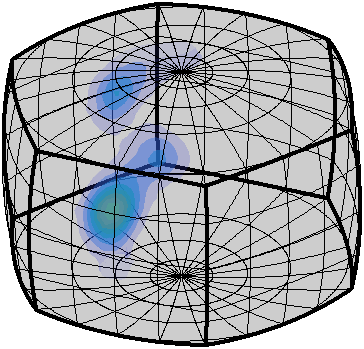}
    \subcaption{ODF reconstructed from \subref{fig:DubnaOptimalSample}}\label{fig:DubnaReconstruction}
  \end{subfigure}
  \hfill
  \begin{subfigure}[t]{0.32\textwidth}
    \centering
    \includegraphics[width = \textwidth]{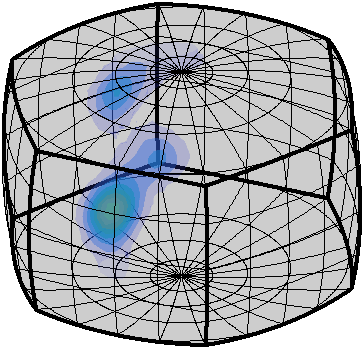}
    \subcaption{ODF reconstructed from \subref{fig:DubnaOptimalSampleWeights}}\label{fig:DubnaWeightsReconstruction}
  \end{subfigure}
  \caption{Optimal samples of $512$ orientations of the Dubna quartzite ODF and the ODFs reconstructed from these samples by kernel density estimation. In \subref{fig:DubnaOptimalSampleWeights}, the area of a marker is proportional to its volume fraction. In \subref{fig:DubnaWeightHistogram}, the volume fractions are given in units of the equal weight $\tfrac1M$, which is marked by the dashed line. The orientation space is represented by three-dimensional axis-angle plots, restricted to the fundamental sector with respect to the trigonal crystal symmetry 321.}\label{fig:DubnaSampling}
\end{figure}

As a second example, we examine the Dubna ODF, which is a standard example from \texttt{MTEX}.
In contrast to the fibre texture of \Cref{sec:MagnesiumSamplingExample}, this ODF is sharply peaked: almost all of the mass is concentrated in a few narrow components, reaching $106$ times the uniform density, while the rest of the fundamental sector for the trigonal crystal symmetry is nearly empty, see \Cref{fig:DubnaODF}. 

\Cref{fig:DubnaOptimalSample,fig:DubnaOptimalSampleWeights} show optimal samples of $M=512$ orientations computed by \Cref{alg:OptimalSampling} at bandwidth $L=64$, both with equal weights and with optimized volume fractions.
\Cref{fig:DubnaReconstruction,fig:DubnaWeightsReconstruction} show the ODFs reconstructed from the two samples by kernel density estimation with a de la Vall\'{e}e Poussin kernel of halfwidth $4.5^\circ$ and $4.3^\circ$, respectively, again chosen to minimize the relative $\Lp{2}$-error (\cref{eq:L2-error}) to $f$.

For equally weighted orientations, the only way to represent a peak of the ODF is to place many orientations inside it.
Optimized volume fractions, in contrast, allow a comparatively small number of orientations to carry a large share of the texture.
This explains why the markers in \Cref{fig:DubnaOptimalSampleWeights} differ so strongly in size.
The distribution of the optimized weights is shown in \Cref{fig:DubnaWeightHistogram}.
As for the magnesium texture, we measure the quality of the samples by the discrepancy, see \Cref{fig:DubnaSamplingError}.

\IfFileExists{Matlab/OptimalSampling_Dubna/SamplingErrorOptimal.txt}{\pgfplotstableread[col sep = tab]{Matlab/OptimalSampling_Dubna/SamplingErrorOptimal.txt}\dubnaoptdata}{}
\IfFileExists{Matlab/OptimalSampling_Dubna/SamplingErrorRandom.txt}{\pgfplotstableread[col sep = tab]{Matlab/OptimalSampling_Dubna/SamplingErrorRandom.txt}\dubnaranddata}{}

\begin{figure}[H]
  \centering
  \begin{subfigure}[t]{0.48\textwidth}
    \IfDataExists[0.8]{Matlab/OptimalSampling_Dubna/SamplingErrorRandom.txt}{\IfDataExists[0.8]{Matlab/OptimalSampling_Dubna/SamplingErrorOptimal.txt}{%
    \begin{tikzpicture}
      \begin{semilogyaxis}[
        width = \textwidth, height = 0.75\textwidth,
        x tick label style = {font = \small},
        y tick label style = {font = \small},
        yminorticks = false,
        grid = major, grid style = {gray!25},
        boxplot/draw direction = y,
        boxplot/every box/.style = {draw = boxblue, fill = boxblueLight, fill opacity = 1, thin},
        boxplot/every median/.style = {draw = boxblue, semithick},
        boxplot/every whisker/.style = {draw = black, semithick},
        xlabel = {Number of orientations $M$},
        xmin = 2.5, xmax = 20.5,
        xtick = {3,7,11,15,19},
        xticklabels = {$2^{3}$,$2^{7}$,$2^{11}$,$2^{15}$,$2^{19}$},
        minor xtick = {4,5,6,8,9,10,12,13,14,16,17,18,20},
        ylabel = {Truncated discrepancy},
        legend columns = 3,
        legend style = {at = {(1,1.2)}, anchor = south, /tikz/every even column/.append style = {column sep = 10pt}},
        legend cell align = left,
        ]
        \addlegendimage{randBoxLegend}
        \addlegendentry{random sampling}
        \addplot[meanRandStyle, forget plot] table[x expr = {log2(\thisrow{NumPoints})}, y = DiscrLMeanRand]{\dubnaranddata};

        \addplot[optStyle] table[x expr = {log2(\thisrow{NumPoints})}, y = DiscrLOpt]{\dubnaoptdata};
        \addlegendentry{optimal sampling}

        \addplot[optWeightStyle] table[x expr = {log2(\thisrow{NumPoints})}, y = DiscrLOptWeights]{\dubnaoptdata};
        \addlegendentry{optimal sampling with volume fractions}

        \randomBoxplots[log2(\boxnumpoints)]{DiscrL}{\dubnaranddata}{17}
      \end{semilogyaxis}
    \end{tikzpicture}}}
    \subcaption{discrepancy truncated at degree $L=64$, as minimized by~\cref{eq:MiniFunctionalE}}\label{fig:DubnaSamplingErrorL}
  \end{subfigure}
  \hfill
  \begin{subfigure}[t]{0.48\textwidth}
    \IfDataExists[0.8]{Matlab/OptimalSampling_Dubna/SamplingErrorRandom.txt}{\IfDataExists[0.8]{Matlab/OptimalSampling_Dubna/SamplingErrorOptimal.txt}{%
    \begin{tikzpicture}
      \begin{semilogyaxis}[
        width = \textwidth, height = 0.75\textwidth,
        x tick label style = {font = \small},
        y tick label style = {font = \small},
        yminorticks = false,
        grid = major, grid style = {gray!25},
        boxplot/draw direction = y,
        boxplot/every box/.style = {draw = boxblue, fill = boxblueLight, fill opacity = 1, thin},
        boxplot/every median/.style = {draw = boxblue, semithick},
        boxplot/every whisker/.style = {draw = black, semithick},
        xlabel = {Number of orientations $M$},
        xmin = 2.5, xmax = 20.5,
        xtick = {3,7,11,15,19},
        xticklabels = {$2^{3}$,$2^{7}$,$2^{11}$,$2^{15}$,$2^{19}$},
        minor xtick = {4,5,6,8,9,10,12,13,14,16,17,18,20},
        ylabel = {Discrepancy},
        ]
        \addplot[meanRandStyle] table[x expr = {log2(\thisrow{NumPoints})}, y = DiscrMeanRand]{\dubnaranddata};

        \addplot[optStyle] table[x expr = {log2(\thisrow{NumPoints})}, y = DiscrOpt]{\dubnaoptdata};

        \addplot[optWeightStyle] table[x expr = {log2(\thisrow{NumPoints})}, y = DiscrOptWeights]{\dubnaoptdata};

        \randomBoxplots[log2(\boxnumpoints)]{Discr}{\dubnaranddata}{17}
      \end{semilogyaxis}
    \end{tikzpicture}}}
    \subcaption{full discrepancy}\label{fig:DubnaSamplingError2L}
  \end{subfigure}
  \caption{Discrepancy error between the Dubna ODF of \Cref{fig:DubnaODF} and orientation sets sampled from it using the three different sampling strategies.
    Shown are \subref{fig:DubnaSamplingErrorL} the minimized value of the functional~\eqref{eq:MiniFunctionalE}, i.e.\ the discrepancy truncated at the bandwidth $L=64$, and \subref{fig:DubnaSamplingError2L} the full discrepancy.
    The boxplots show the distribution of the error over $100$ random draws for each sample size, while the blue curve shows the corresponding mean.}\label{fig:DubnaSamplingError}
\end{figure}

\subsubsection{Example on the Sphere: A Measured Quartz Pole Figure}\label{sec:OptimalSamplingSphere}

Although this paper is concerned with orientations, the same construction applies unchanged to directions, where the relevant quantities are pole figures, inverse pole figures and directional properties rather than ODFs.
A representative set of directions is what one needs whenever a direction-dependent property, e.g.\ a Young's modulus, a thermal conductivity or a diffraction intensity, has to be averaged over a measured pole figure, or whenever a pole figure has to be handed to a simulation as a finite list of directions.

In the functional~\eqref{eq:MiniFunctionalE} the generalized spherical harmonics $\WignerD{\ell}{k}{k'}$ are then replaced by the spherical harmonics $\SphHarm{\ell}{k}$, the orientations $\mat R_{m}$ by directions $\vec v_{m}\in\S{2}$ on the $2$-sphere, and the misorientation-based distance kernel by its spherical counterpart $K(\vec v_{1},\vec v_{2}) = -\norm{\vec v_{1}-\vec v_{2}}$.
Everything else carries over almost verbatim: the volume fractions are optimized on the simplex~\eqref{eq:Simplex}, the directions are moved along the great circles of the sphere, and the gradient (or quasi-Newton direction) driving them is again computed in the frequency domain, with the spherical harmonic calculus taking the role of the harmonic vector field calculus of~\cite{Hielscher2026c}.
The spherical version, cf.~\cite{Graef2012}, is likewise available in \texttt{MTEX}~7.2.0.

\begin{figure}[H]
  \centering
  \begin{subfigure}[t]{0.24\textwidth}
    \centering
    \includegraphics[width = \textwidth]{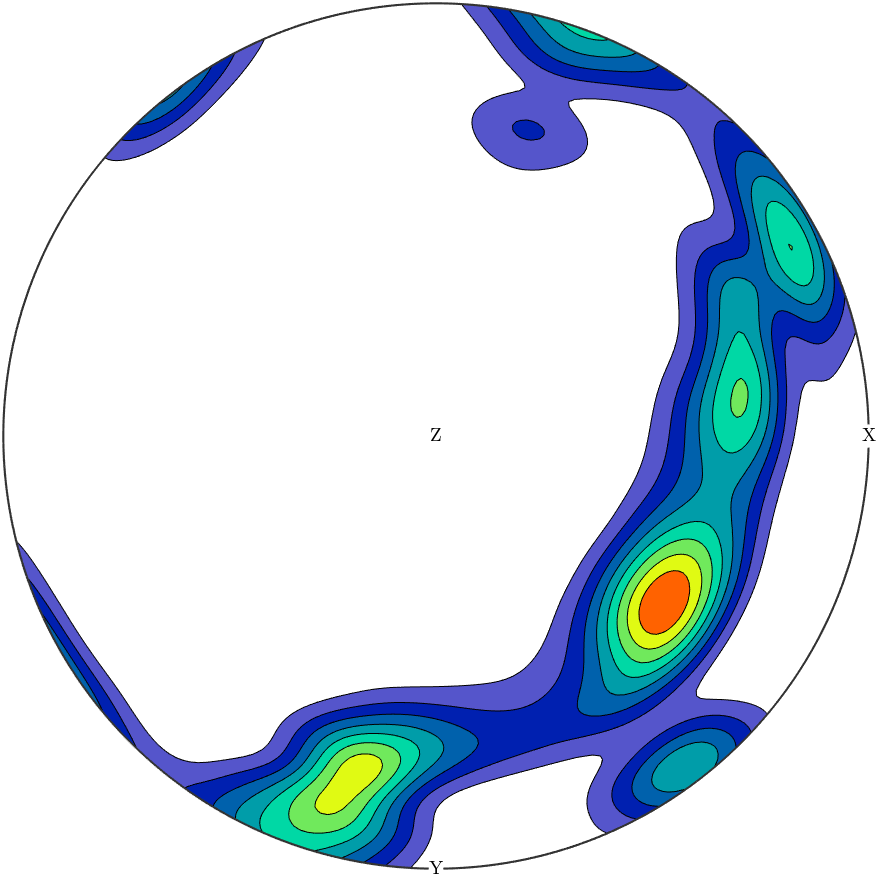}
    \subcaption{initial pole figure}\label{fig:PoleFigure}
  \end{subfigure}
  \begin{subfigure}[t]{0.24\textwidth}
    \centering
    \includegraphics[width = \textwidth]{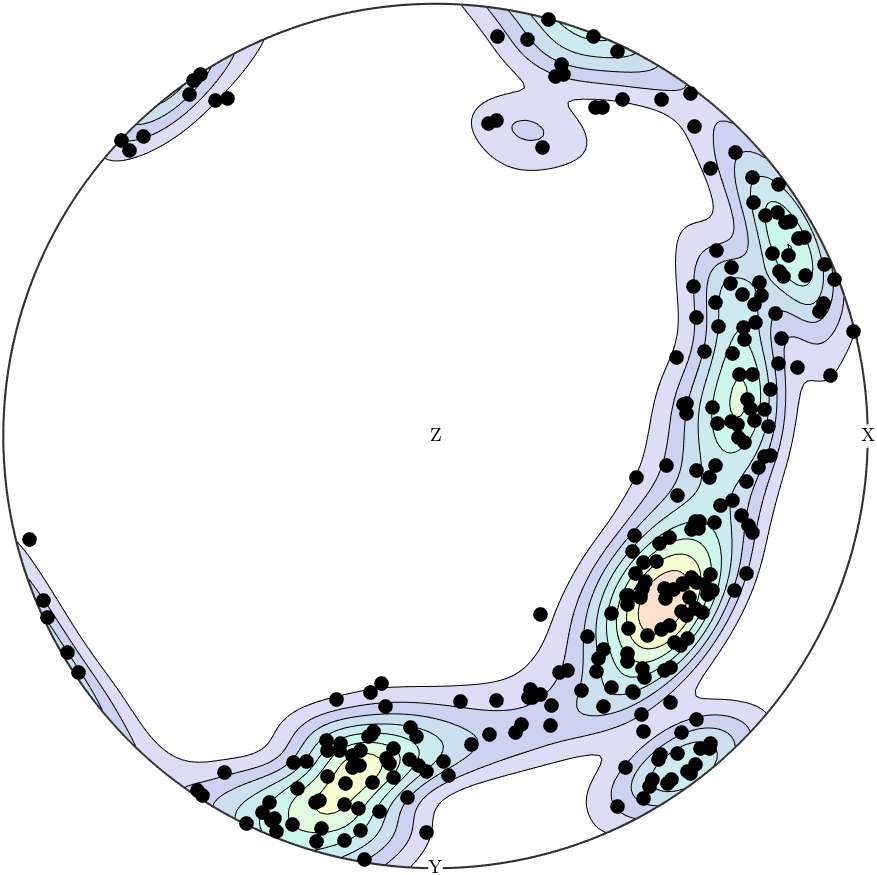}
    \subcaption{$256$ directions, randomly sampled}\label{fig:PoleFigureDensityDiscrete}
  \end{subfigure}
  \begin{subfigure}[t]{0.24\textwidth}
    \centering
    \includegraphics[width = \textwidth]{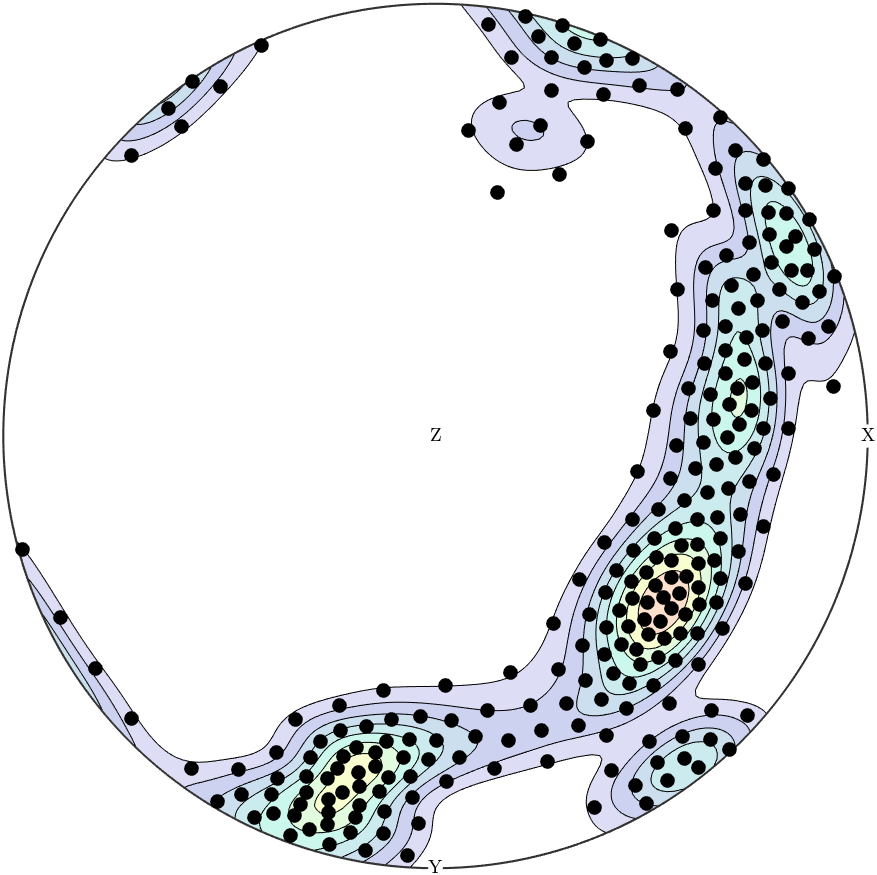}
    \subcaption{$256$ directions, optimally sampled with equal weights}\label{fig:PoleFigureDensity}
  \end{subfigure}
  \begin{subfigure}[t]{0.24\textwidth}
    \centering
    \includegraphics[width = \textwidth]{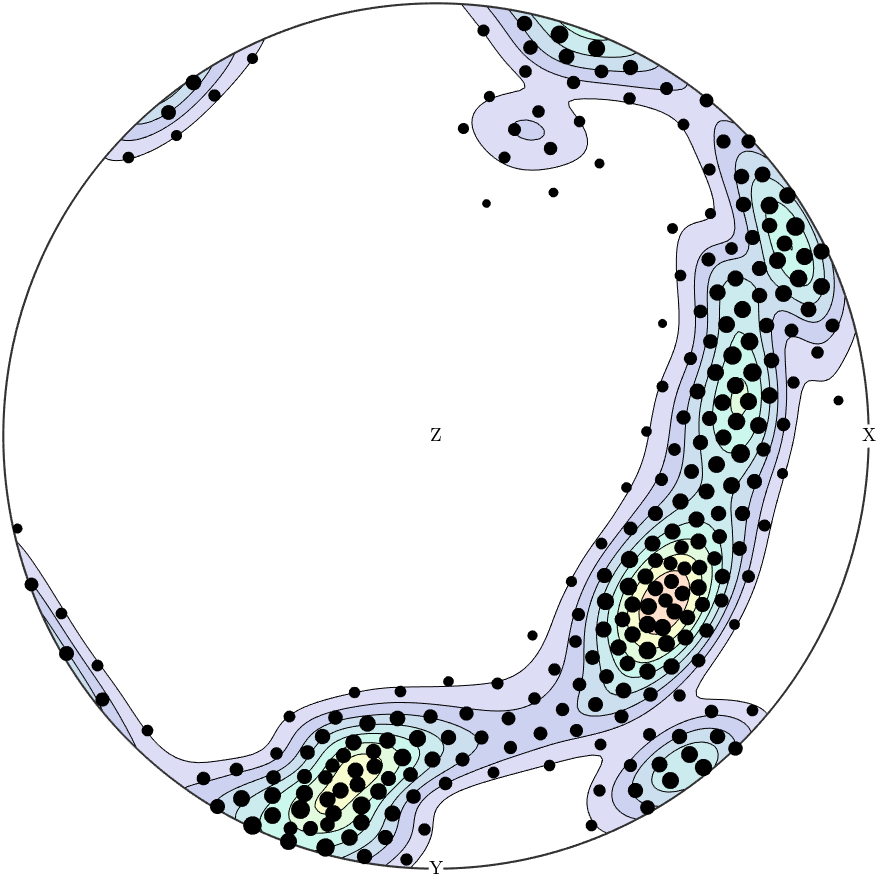}
    \subcaption{$256$ directions, optimally sampled with optimized volume fractions}\label{fig:PoleFigureDensityWeights}
  \end{subfigure}
  \\[1ex]
  \begin{subfigure}[t]{0.24\textwidth}
    \centering
    \weightHistogram{width = 1.25\textwidth, height = 1.15\textwidth,xmin = 0.5, xmax = 1.4, xtick = {0.6,0.8,1,1.2}} {Matlab/OptimalSampling_S2/optimizedWeights_hist.txt}{256}
    \subcaption{distribution of the optimized volume fractions from \subref{fig:PoleFigureDensityWeights}}\label{fig:PoleFigureWeightHistogram}
  \end{subfigure}
  \begin{subfigure}[t]{0.24\textwidth}
    \centering
    \includegraphics[width = \textwidth]{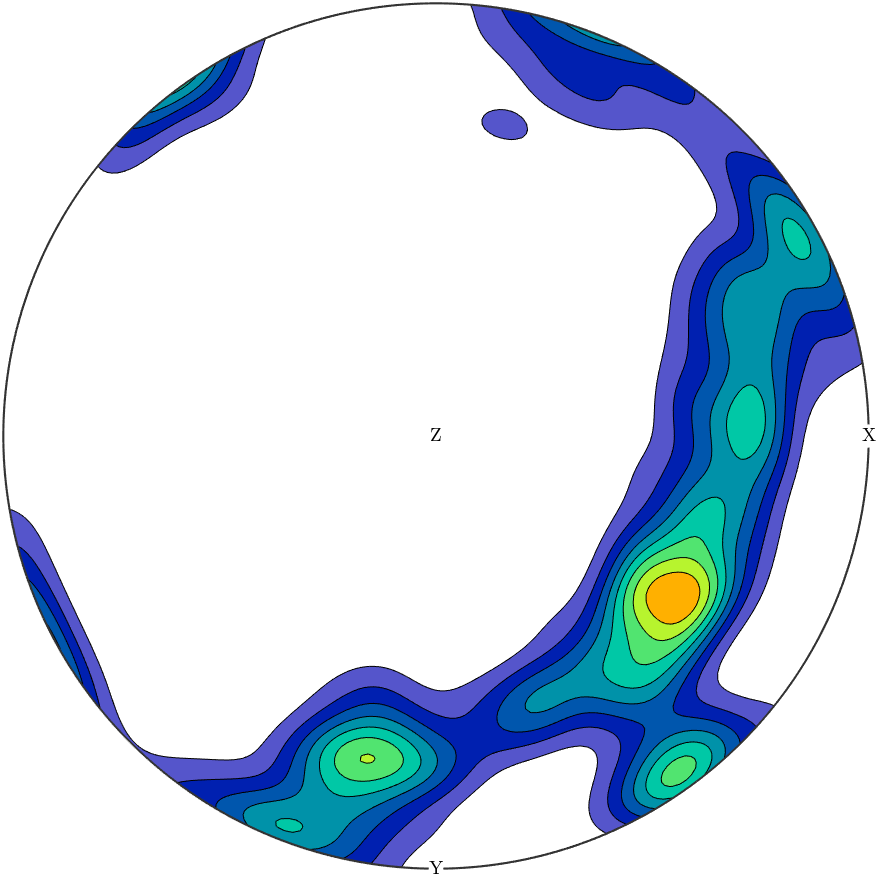}
    \subcaption{density reconstructed from the sample in \subref{fig:PoleFigureDensityDiscrete}}\label{fig:PoleFigureDiscreteReconstruction}
  \end{subfigure}
  \begin{subfigure}[t]{0.24\textwidth}
    \centering
    \includegraphics[width = \textwidth]{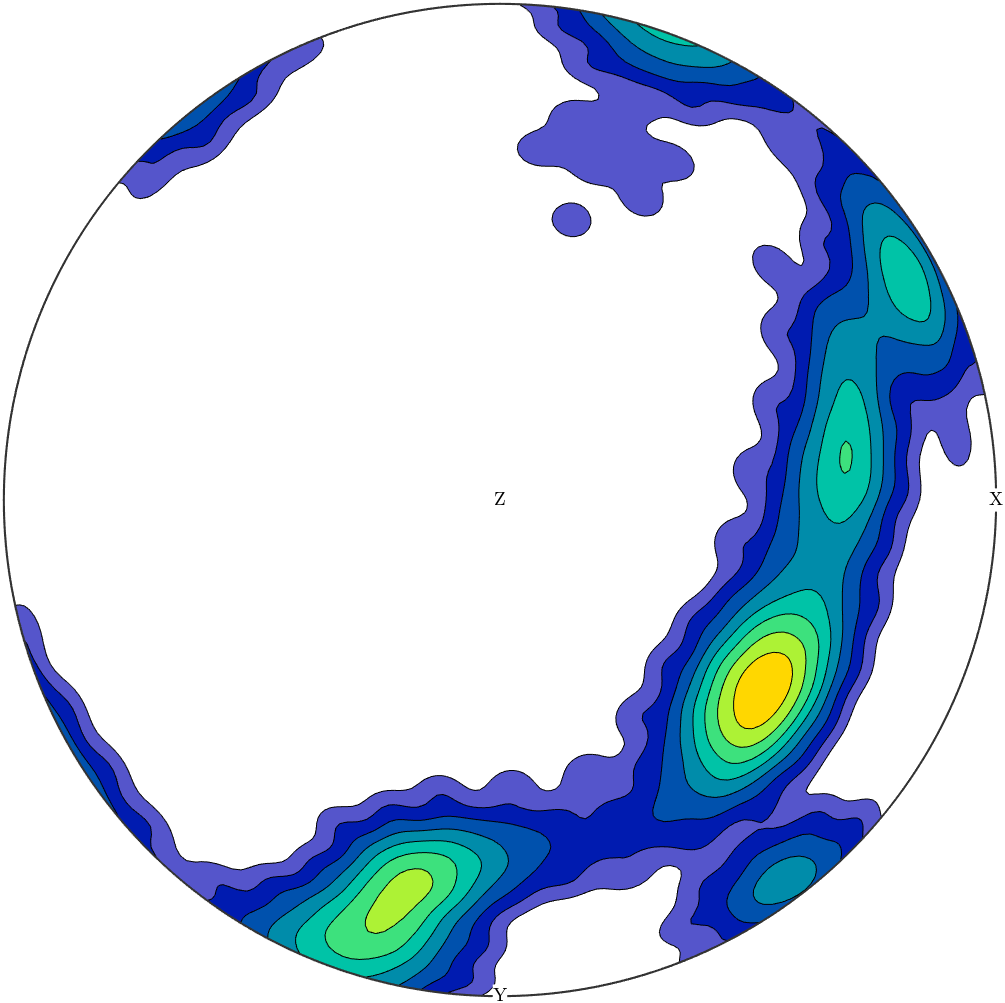}
    \subcaption{density reconstructed from the sample in \subref{fig:PoleFigureDensity}}\label{fig:PoleFigureReconstruction}
  \end{subfigure}
  \begin{subfigure}[t]{0.24\textwidth}
    \centering
    \includegraphics[width = \textwidth]{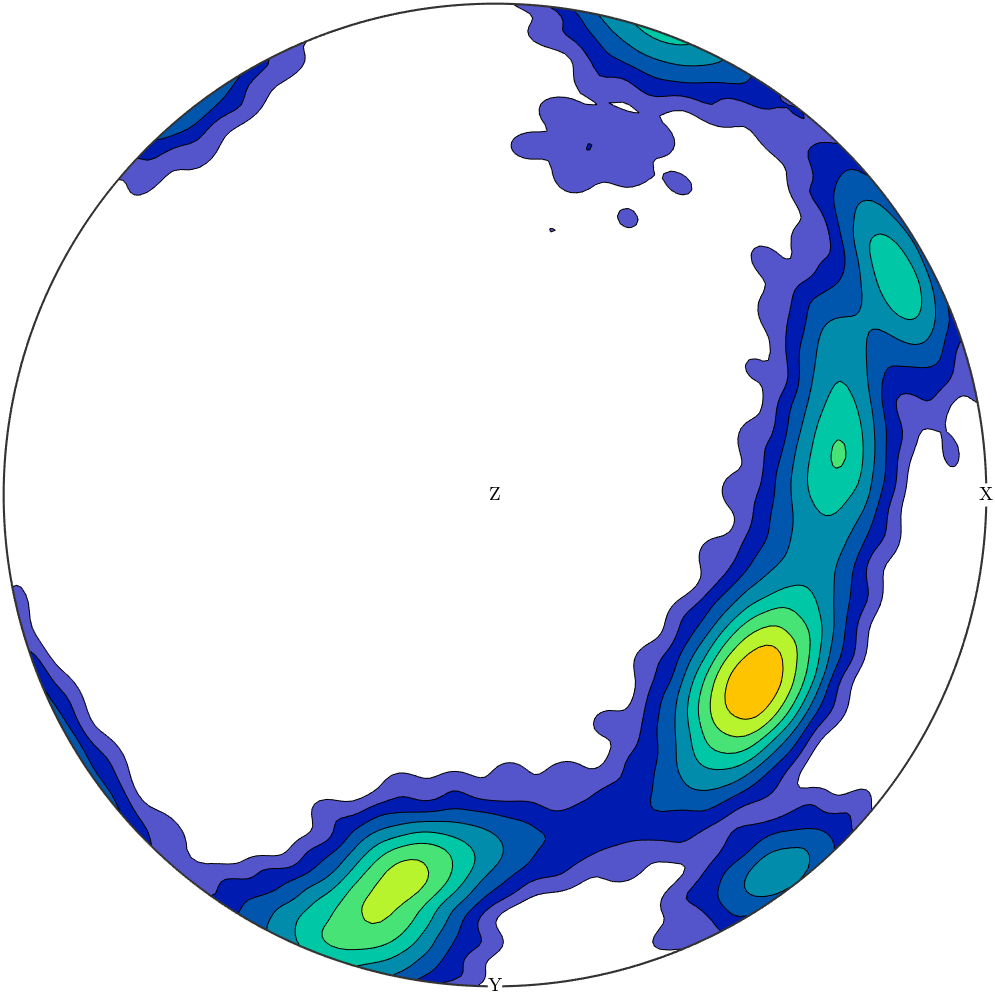}
    \subcaption{density reconstructed from the sample in \subref{fig:PoleFigureDensityWeights}}\label{fig:PoleFigureWeightsReconstruction}
  \end{subfigure}
  \caption{Optimal samples of $256$ directions of the $(10\bar10)$ pole density function of the Dubna quartz data, and the densities reconstructed from them by kernel density estimation. The contour plot underlying \subref{fig:PoleFigureDensityDiscrete}, \subref{fig:PoleFigureDensity} and \subref{fig:PoleFigureDensityWeights} is the pole density function itself; in \subref{fig:PoleFigureDensityWeights} the diameter of a marker is proportional to its volume fraction, in \subref{fig:PoleFigureWeightHistogram} the volume fractions are given in units of the equal weight $\tfrac1{256}$, which is marked by the dashed line. Upper hemisphere, equal-area projection.}\label{fig:CompactificationPoleFigure}
\end{figure}

As an example, we return to the quartzite specimen of \Cref{sec:DubnaExample} and sample its measured $(10\bar10)$ pole figure, see \Cref{fig:PoleFigure}.
\Cref{fig:PoleFigureDensity,fig:PoleFigureDensityWeights} show optimal samples of $M=256$ directions, where the density $f$ is illustrated in the background.
The optimal samples are computed with a bandwidth of $L=128$, once with equal weights $\omega_{m}=\tfrac1{256}$ and once with optimized volume fractions; both start from the same random draw from $f$, which is shown in \Cref{fig:PoleFigureDensityDiscrete} for comparison and already displays the clusters and gaps that a random draw of this size cannot avoid.
In either case the directions follow the girdle of the pole figure and thin out towards its empty interior, and where the volume fractions are free, they additionally grade the mass with the density, which is why the markers in \Cref{fig:PoleFigureDensityWeights} shrink towards the weakly populated regions.

As before, the kernel density reconstruction of the illustrated samples is shown in \Cref{fig:PoleFigureDiscreteReconstruction,fig:PoleFigureReconstruction,fig:PoleFigureWeightsReconstruction}.
The two optimal samples reproduce the girdle and its maxima, whereas the random sample turns them into a chain of blobs.
The kernel halfwidth is again chosen to minimize the $\Lp{2}$-error (\cref{eq:L2-error}), which yields $6.2^\degree$ for the random sample and $3.5^\degree$ and $3.3^\degree$ for the optimal samples with equal weights and with optimized volume fractions, respectively.
Consequently, the reconstruction of the random sample in \Cref{fig:PoleFigureDiscreteReconstruction} appears much smoother than the other two, because its optimal kernel halfwidth is much larger.
Nevertheless, its discrepancy error is much larger, as shown in~\Cref{fig:PoleFigureSamplingError}.
As for the other two examples, \Cref{fig:PoleFigureSamplingErrorL} shows the value of the minimized functional~\eqref{eq:MiniFunctionalE}, i.e.\ the discrepancy truncated at the bandwidth $L=128$, and \Cref{fig:PoleFigureSamplingError2L} the full discrepancy of the samples with respect to the initial pole density function.

\IfFileExists{Matlab/OptimalSampling_S2/PoleFigureSamplingErrorOptimal.txt}{\pgfplotstableread[col sep = tab]{Matlab/OptimalSampling_S2/PoleFigureSamplingErrorOptimal.txt}\pfoptdata}{}
\IfFileExists{Matlab/OptimalSampling_S2/PoleFigureSamplingErrorRandom.txt}{\pgfplotstableread[col sep = tab]{Matlab/OptimalSampling_S2/PoleFigureSamplingErrorRandom.txt}\pfranddata}{}

\begin{figure}[H]
  \centering
  \begin{subfigure}[t]{0.48\textwidth}
    \IfDataExists[0.8]{Matlab/OptimalSampling_S2/PoleFigureSamplingErrorRandom.txt}{\IfDataExists[0.8]{Matlab/OptimalSampling_S2/PoleFigureSamplingErrorOptimal.txt}{%
    \begin{tikzpicture}
      \begin{semilogyaxis}[
        width = \textwidth, height = 0.75\textwidth,
        x tick label style = {font = \small},
        y tick label style = {font = \small},
        yminorticks = false,
        grid = major, grid style = {gray!25},
        boxplot/draw direction = y,
        boxplot/every box/.style = {draw = boxblue, fill = boxblueLight, fill opacity = 1, thin},
        boxplot/every median/.style = {draw = boxblue, semithick},
        boxplot/every whisker/.style = {draw = black, semithick},
        xlabel = {Number of directions $M$},
        xmin = 2.5, xmax = 20.5,
        xtick = {3,7,11,15,19},
        xticklabels = {$2^{3}$,$2^{7}$,$2^{11}$,$2^{15}$,$2^{19}$},
        minor xtick = {4,5,6,8,9,10,12,13,14,16,17,18,20},
        ylabel = {Truncated discrepancy},
        legend columns = 3,
        legend style = {at = {(1,1.2)}, anchor = south, /tikz/every even column/.append style = {column sep = 10pt}},
        legend cell align = left,
        ]
        \addlegendimage{randBoxLegend}
        \addlegendentry{random sampling}
        \addplot[meanRandStyle, forget plot] table[x expr = {log2(\thisrow{NumPoints})}, y = DiscrLMeanRand]{\pfranddata};

        \addplot[optStyle] table[x expr = {log2(\thisrow{NumPoints})}, y = DiscrLOpt]{\pfoptdata};
        \addlegendentry{optimal sampling}

        \addplot[optWeightStyle] table[x expr = {log2(\thisrow{NumPoints})}, y = DiscrLOptWeights]{\pfoptdata};
        \addlegendentry{optimal sampling with volume fractions}

        \randomBoxplots[log2(\boxnumpoints)]{DiscrL}{\pfranddata}{17}
      \end{semilogyaxis}
    \end{tikzpicture}}}
    \subcaption{discrepancy truncated at degree $L=128$, as minimized by~\cref{eq:MiniFunctionalE}}\label{fig:PoleFigureSamplingErrorL}
  \end{subfigure}
  \hfill
  \begin{subfigure}[t]{0.48\textwidth}
    \IfDataExists[0.8]{Matlab/OptimalSampling_S2/PoleFigureSamplingErrorRandom.txt}{\IfDataExists[0.8]{Matlab/OptimalSampling_S2/PoleFigureSamplingErrorOptimal.txt}{%
    \begin{tikzpicture}
      \begin{semilogyaxis}[
        width = \textwidth, height = 0.75\textwidth,
        x tick label style = {font = \small},
        y tick label style = {font = \small},
        yminorticks = false,
        grid = major, grid style = {gray!25},
        boxplot/draw direction = y,
        boxplot/every box/.style = {draw = boxblue, fill = boxblueLight, fill opacity = 1, thin},
        boxplot/every median/.style = {draw = boxblue, semithick},
        boxplot/every whisker/.style = {draw = black, semithick},
        xlabel = {Number of directions $M$},
        xmin = 2.5, xmax = 20.5,
        xtick = {3,7,11,15,19},
        xticklabels = {$2^{3}$,$2^{7}$,$2^{11}$,$2^{15}$,$2^{19}$},
        minor xtick = {4,5,6,8,9,10,12,13,14,16,17,18,20},
        ylabel = {Discrepancy},
        ]
        \addplot[meanRandStyle] table[x expr = {log2(\thisrow{NumPoints})}, y = DiscrMeanRand]{\pfranddata};

        \addplot[optStyle] table[x expr = {log2(\thisrow{NumPoints})}, y = DiscrOpt]{\pfoptdata};

        \addplot[optWeightStyle] table[x expr = {log2(\thisrow{NumPoints})}, y = DiscrOptWeights]{\pfoptdata};

        \randomBoxplots[log2(\boxnumpoints)]{Discr}{\pfranddata}{17}
      \end{semilogyaxis}
    \end{tikzpicture}}}
    \subcaption{full discrepancy}\label{fig:PoleFigureSamplingError2L}
  \end{subfigure}
  \caption{Discrepancy error of $M$ directions sampled from the $(10\bar10)$ pole density of \Cref{fig:CompactificationPoleFigure}, for the two optimal samples and for random sampling from that density.
    Shown are \subref{fig:PoleFigureSamplingErrorL} the minimized value of the functional~\eqref{eq:MiniFunctionalE}, i.e.\ the discrepancy truncated at the bandwidth $L=128$, and \subref{fig:PoleFigureSamplingError2L} the full discrepancy.
    The boxplots show the distribution of the error over $100$ random draws per sample size, while the blue curve shows their mean.}\label{fig:PoleFigureSamplingError}
\end{figure}


\section{Optimal Sampling within the Particle Route}\label{sec:ParticleOptimalSampling}

We can now improve the particle method introduced in \Cref{sec:ParticleMethod} by replacing the random orientation sample with an optimal sample that represents the initial ODF as accurately as a considerably larger random sample, see \Cref{fig:MgSamplingError}.
As a result, fewer orientations suffice for the same discretization error, which also leads to faster computations in the subsequent simulation of the texture evolution.
Computing the optimal sample is itself time-consuming, but it has to be done only once.

The resulting method is summarized in \Cref{alg:ParticleOptimalMethod}.

\vspace{0.6cm}
\begin{algorithm}[H]
  \caption{The Particle Method using Optimal Sampling}\label{alg:ParticleOptimalMethod}
  \SetAlgoLined
  \KwInput{\begin{tabular}[t]{p{4.5cm}ll}
    $f_{0}\colon\SO3\to\IR$ & Initial ODF \\
    $\vec\Omega\colon[0,T]\times\SO3\to\IR^{3}$ & Rotation vector\\
    $M\in\IN$ & Number of orientations \\
    $N\in\IN$ & Number of time steps
  \end{tabular}
  }
  Compute an optimal sample $\mat R_{1}^{0},\mat R_{2}^{0},\dots,\mat R_{M}^{0}$ of $f_{0}$ with volume fractions $\omega_{1},\omega_{2},\dots,\omega_{M}$ using \Cref{alg:OptimalSampling}.
  The volume fractions are either optimized or equal weights. \\
  \For{$n=0$ \KwTo $N-1$}{
    $\mat R_{m}^{n+1} = \exp_{\mat R_{m}^{n}}\left(\tfrac{T}N \, \vec\Omega(\tfrac{nT}N,\mat R_{m}^{n})\right)$ for all $m=1,\dots,M$
  }
  Estimate $\tilde f$ by kernel density estimation from $(\mat R_{1}^{N},\omega_{1}),(\mat R_{2}^{N},\omega_{2}), \dots, (\mat R_{M}^{N},\omega_{M})$. \\
  \KwOutput{Deformed ODF $\tilde f$ at time $T$}
\end{algorithm}
\vspace{0.6cm}

\paragraph{The Updated Particle Method on the Magnesium Example.}
We simulate texture evolution using \Cref{alg:ParticleOptimalMethod} with $N=180$ explicit Euler steps and $M=512$ optimally sampled orientations.
We compare two simulations, one using equal weights and the other using optimal volume fractions.
The initial samples and their kernel density reconstructions are already shown in orientation space in \Cref{fig:MgSampling}.
Note that the halfwidths of the de la Vall\'{e}e Poussin kernels used for the density reconstruction are again chosen to minimize the $\Lp{2}$-error (\cref{eq:L2-error}) of the reconstructed initial ODF.

\begin{figure}[H]
  \centering
  \setlength{\figImgW}{0.22\textwidth}%
  \setlength{\figImgH}{1.07343\figImgW}
  \setlength{\figBarH}{\dimexpr 1.91750\figImgH+1pt+0.6em\relax}
  \setlength{\figBarH}{1.01193\figBarH}
  \begin{minipage}[t]{0.04\textwidth}
    \centering
    \rotatebox{90}{\parbox{\figImgH}{\centering\small equal weights}}\\[0.6em]
    \rotatebox{90}{\parbox{\figImgH}{\centering\small optimal volume fractions}}
  \end{minipage}\hfill
  \begin{subfigure}[t]{\figImgW}
    \centering
    \includegraphics[width = \textwidth]{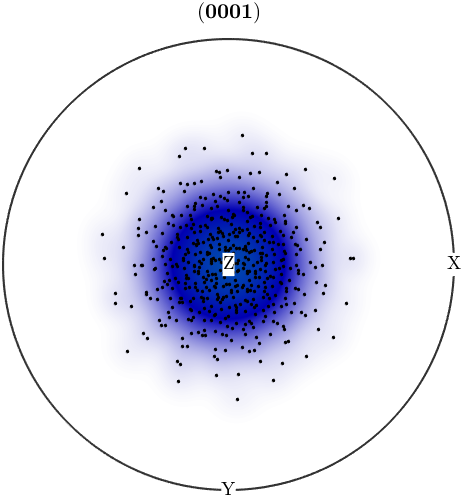}\\[0.6em]
    \includegraphics[width = \textwidth]{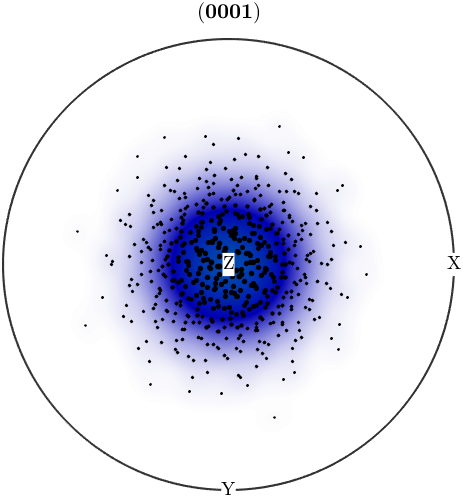}
    \subcaption{Reconstructed initial ODF, $\eps_{\mathrm{eq}}=0\%$}\label{fig:MgOptimalSamplePoleFigure}
  \end{subfigure}\hfill
  \begin{subfigure}[t]{\figImgW}
    \centering
    \includegraphics[width = \textwidth]{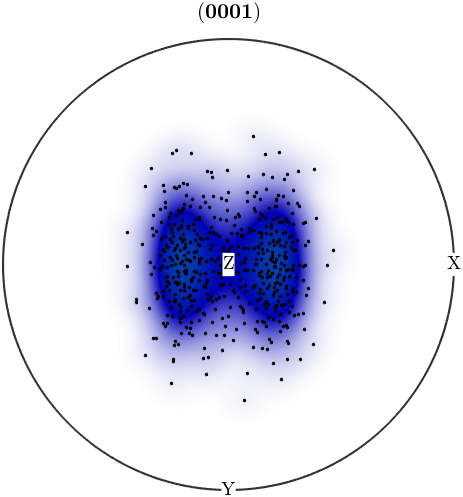}\\[0.6em]
    \includegraphics[width = \textwidth]{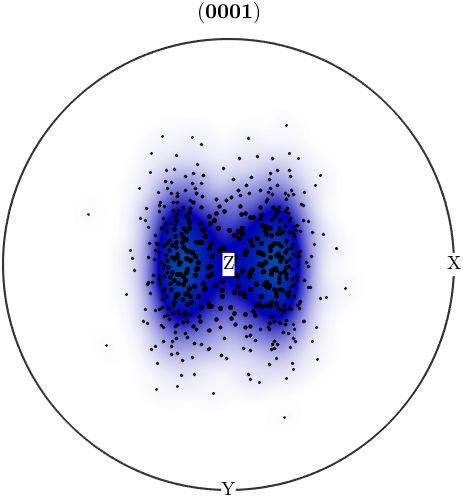}
    \subcaption{$\eps_{\mathrm{eq}}=23.3\%$}
  \end{subfigure}\hfill
  \begin{subfigure}[t]{\figImgW}
    \centering
    \includegraphics[width = \textwidth]{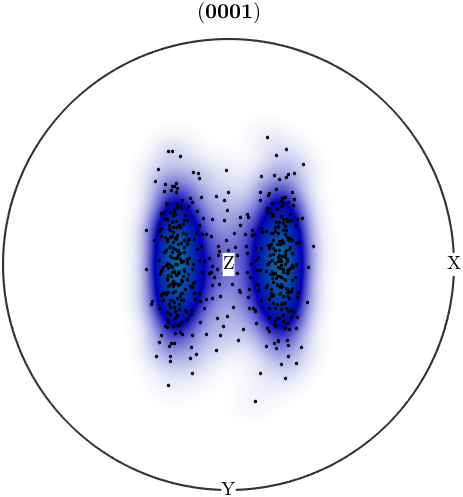}\\[0.6em]
    \includegraphics[width = \textwidth]{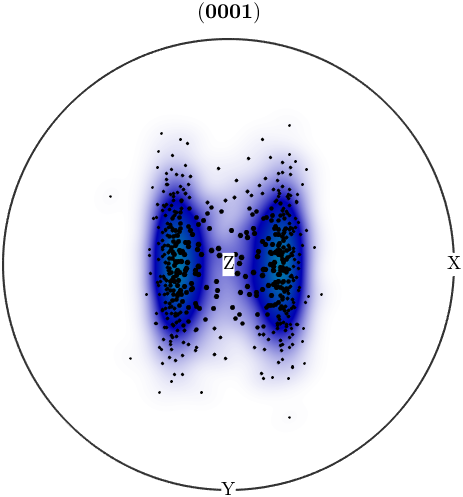}
    \subcaption{$\eps_{\mathrm{eq}}=46.7\%$}
  \end{subfigure}\hfill
  \begin{subfigure}[t]{\figImgW}
    \centering
    \includegraphics[width = \textwidth]{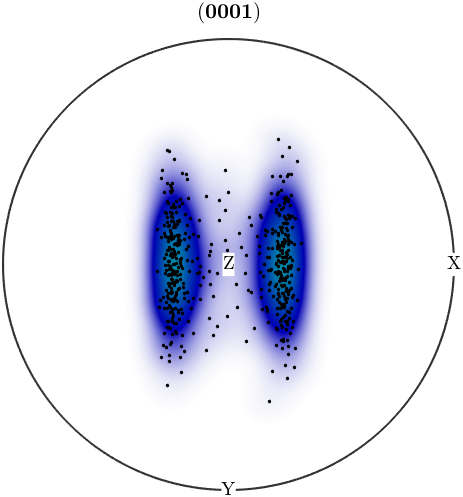}\\[0.6em]
    \includegraphics[width = \textwidth]{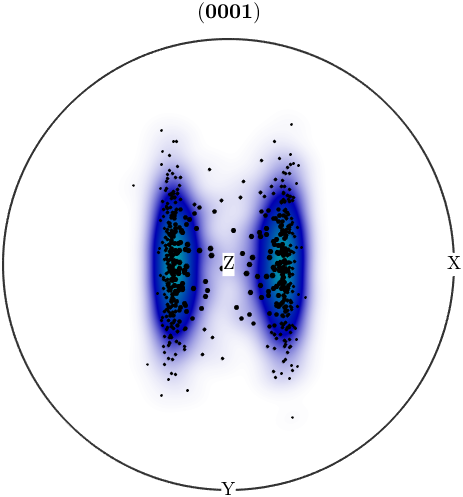}
    \subcaption{$\eps_{\mathrm{eq}}=70\%$}
  \end{subfigure}\hfill
  \begin{minipage}[t]{0.03\textwidth}
    \raisebox{\dimexpr 0.92354\figImgH-\figBarH\relax}{\includegraphics[height = \figBarH,trim={8.3in 0 0 0.29in},clip]{Matlab/PlasticityMagnesium/images/ColorbarLargeMg.png}}
  \end{minipage}
  \caption{Simulation of texture evolution in rolled magnesium under uniaxial tension using the particle method with optimal sampling of \Cref{alg:ParticleOptimalMethod} with $N=180$ time steps, starting from $M=512$ optimally sampled orientations, with equal weights in the upper row and with optimal volume fractions in the lower row.
    Shown is the $c$-axis pole figure of the orientations and of the ODF reconstructed from the transported orientations by kernel density estimation (halfwidth $5.9^{\circ}$ and $5.3^{\circ}$, respectively).
    The deformation is parametrized by the accumulated von Mises equivalent strain $\eps_{\mathrm{eq}}$, ranging from the undeformed state up to $70\%$.
    In the lower row, the area of a marker is proportional to its volume fraction.}\label{fig:OptimalODFEvolutionMg}
\end{figure}

Selected snapshots of the texture evolution simulations are shown in \Cref{fig:OptimalODFEvolutionMg}.
Videos of the full time evolution underlying these snapshots are available in the accompanying repository, see the Code Availability section below.

Both simulations reproduce the same reorientation of the $c$-axes as the random sample of $2^{15}$ orientations in \Cref{fig:RandomODFEvolutionMg}, although they use $64$ times fewer orientations.
Since each orientation is transported independently, the cost of every time step is reduced by the same factor.
How many orientations are actually needed for a given accuracy, with and without optimal sampling, is investigated quantitatively in the following section.


\section{Numerical Comparison of the Plasticity Simulation Methods}\label{sec:NumericalComparison}

The three different setups of the particle method and the harmonic method all visually reproduce the same reorientation of the $c$-axis pole figure.
Nevertheless, the harmonic method operates on the ODF throughout and therefore requires neither an initial sampling step nor a subsequent kernel density estimation.
The latter is the reason why the results of the particle method appear visibly smoother.

How can the methods be compared quantitatively?
In the \hyperref[sec:WhyDiscrepancy]{Appendix}, we explain why we use the discrepancy to quantify the similarity between two ODFs or between an ODF and a sample.
In contrast to \Cref{sec:ExamplesOptimalSampling}, however, we now consider the discrepancy not after the sampling but after the simulation, and examine how far the simulated solution deviates from the ``exact'' solution.

The problem is that we do not have an exact solution against which to measure the error.
We therefore use the solution obtained with the harmonic method with subsequent slight smoothing, shown in the second row of \Cref{fig:HarmonicODFEvolutionMg}, as a reference and compare the different particle-method solutions with it.
Although using the harmonic solution as a reference may seem surprising at this point, in \Cref{sec:OlivineExample} we will consider an example for which an exact solution is available, and we will demonstrate that the harmonic method provides a significantly more accurate approximation than the particle method.

The resulting discrepancy errors are displayed in \Cref{fig:DeformSamplingErrorHarmonic}.
The results show that the number of orientations can be reduced by up to an order of magnitude when using optimal sampling instead of random sampling while maintaining comparable accuracy.
For large $M$, all curves level off at the error of the harmonic reference solution itself.

\IfFileExists{Matlab/OptimalSampling_Magnesium/DeformationSamplingErrorOptimal.txt}{\pgfplotstableread[col sep = tab]{Matlab/OptimalSampling_Magnesium/DeformationSamplingErrorOptimal.txt}\deformoptdata}{}
\IfFileExists{Matlab/OptimalSampling_Magnesium/DeformationSamplingErrorRandom.txt}{\pgfplotstableread[col sep = tab]{Matlab/OptimalSampling_Magnesium/DeformationSamplingErrorRandom.txt}\deformranddata}{}

\begin{figure}[H]
  \centering
  \IfDataExists[0.5]{Matlab/OptimalSampling_Magnesium/DeformationSamplingErrorRandom.txt}{\IfDataExists[0.5]{Matlab/OptimalSampling_Magnesium/DeformationSamplingErrorOptimal.txt}{%
  \begin{tikzpicture}
    \begin{semilogyaxis}[
      width = 0.8\textwidth, height = 0.45\textwidth,
      x tick label style = {font = \small},
      y tick label style = {font = \small},
      yminorticks = false,
      grid = major, grid style = {gray!25},
      boxplot/draw direction = y,
      boxplot/every box/.style = {draw = boxblue, fill = boxblueLight, fill opacity = 1, thin},
      boxplot/every median/.style = {draw = boxblue, semithick},
      boxplot/every whisker/.style = {draw = black, semithick},
      legend cell align = left,
      xlabel = {Number of Orientations $M$},
      xmin = 2.5, xmax = 20.5,
      xtick = {3,5,7,9,11,13,15,17,19},
      xticklabels = {$2^{3}$,$2^{5}$,$2^{7}$,$2^{9}$,$2^{11}$,$2^{13}$,$2^{15}$,$2^{17}$,$2^{19}$},
      minor xtick = {4,6,8,10,12,14,16,18,20},
      ylabel = {Discrepancy error}]
      \addlegendimage{randBoxLegend}
      \addlegendentry{random sampling}
      \addplot[meanRandStyle, forget plot] table[x expr = {log2(\thisrow{NumPoints})}, y = DiscrMeanRand]{\deformranddata};
      \addplot[optStyle] table[x expr = {log2(\thisrow{NumPoints})}, y = DiscrOpt]{\deformoptdata};
      \addlegendentry{optimal sampling}
      \addplot[optWeightStyle] table[x expr = {log2(\thisrow{NumPoints})}, y = DiscrOptWeights]{\deformoptdata};
      \addlegendentry{\shortstack[l]{optimal sampling\\with volume fractions}}
      \randomBoxplots[log2(\boxnumpoints)]{Discr}{\deformranddata}{17}
    \end{semilogyaxis}
  \end{tikzpicture}}}
  \caption{Discrepancy error after deforming $M$ orientations sampled from the fibre ODF of the magnesium example.
    The texture evolution is performed using the particle methods of \Cref{alg:ParticleMethod,alg:ParticleOptimalMethod} over $N=180$ Euler steps.
    The error is measured against the solution of the harmonic method, see the second row of \Cref{fig:HarmonicODFEvolutionMg}.
    The boxplots show the distribution of the error over $100$ random draws for each sample size, while the blue curve shows the corresponding mean error.}\label{fig:DeformSamplingErrorHarmonic}
\end{figure}
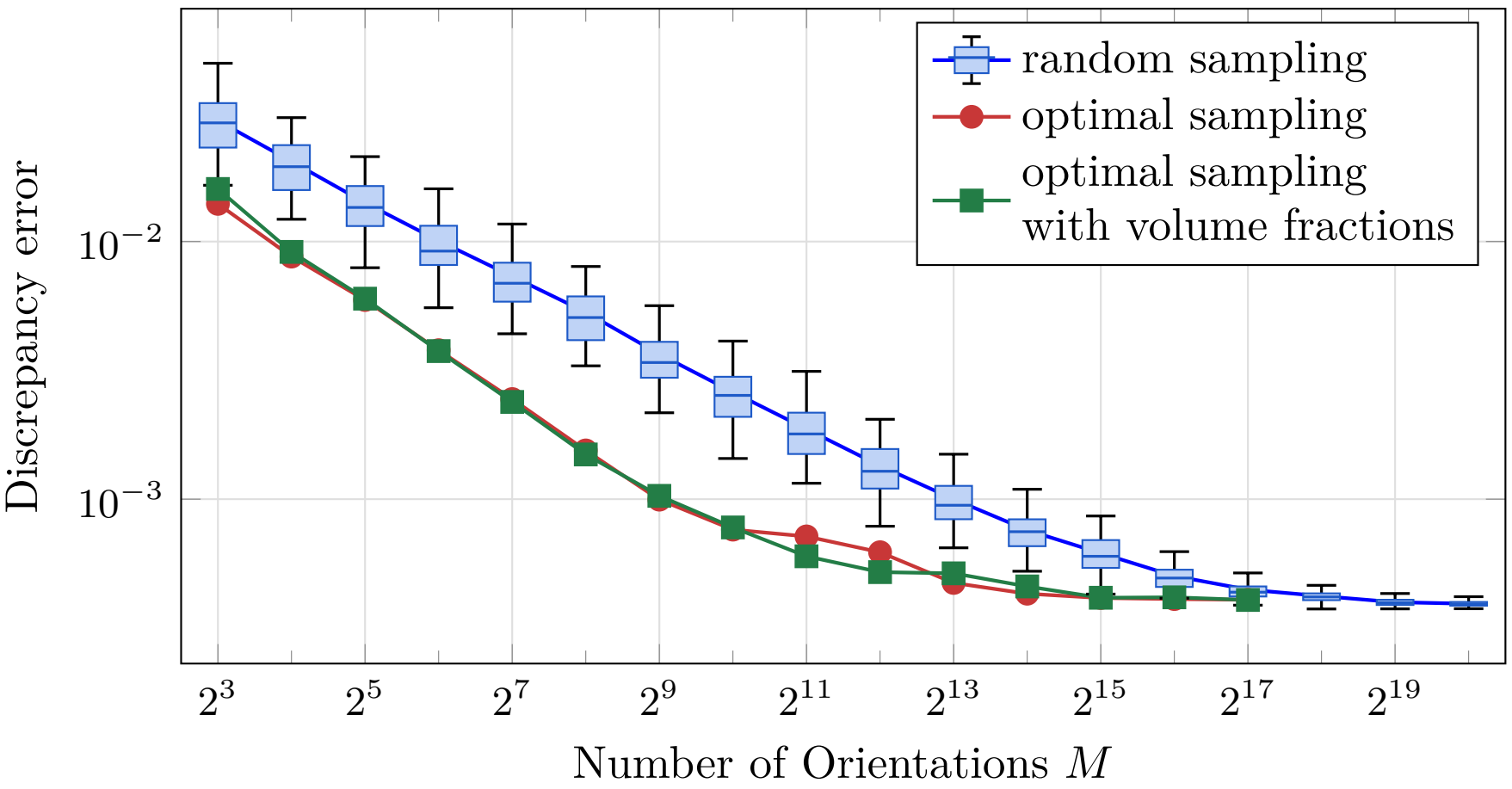


\section{Example: Olivine under Single Slip}\label{sec:OlivineExample}

For one particular setting the transport equation~\eqref{eq:TransportGleichung} can be solved in closed form, which allows us to measure the error of all three simulations against the true solution.
Ribe et al.~\cite{Ribe2018} showed that for an olivine aggregate with an initially uniform ODF that deforms by a single slip system the solution of~\eqref{eq:TransportGleichung} is, at every finite strain, a function of the Schmid tensor alone and can be written down explicitly.
In \texttt{MTEX}~7.2.0 this is available as an object of class \texttt{SO3FunSBF}.

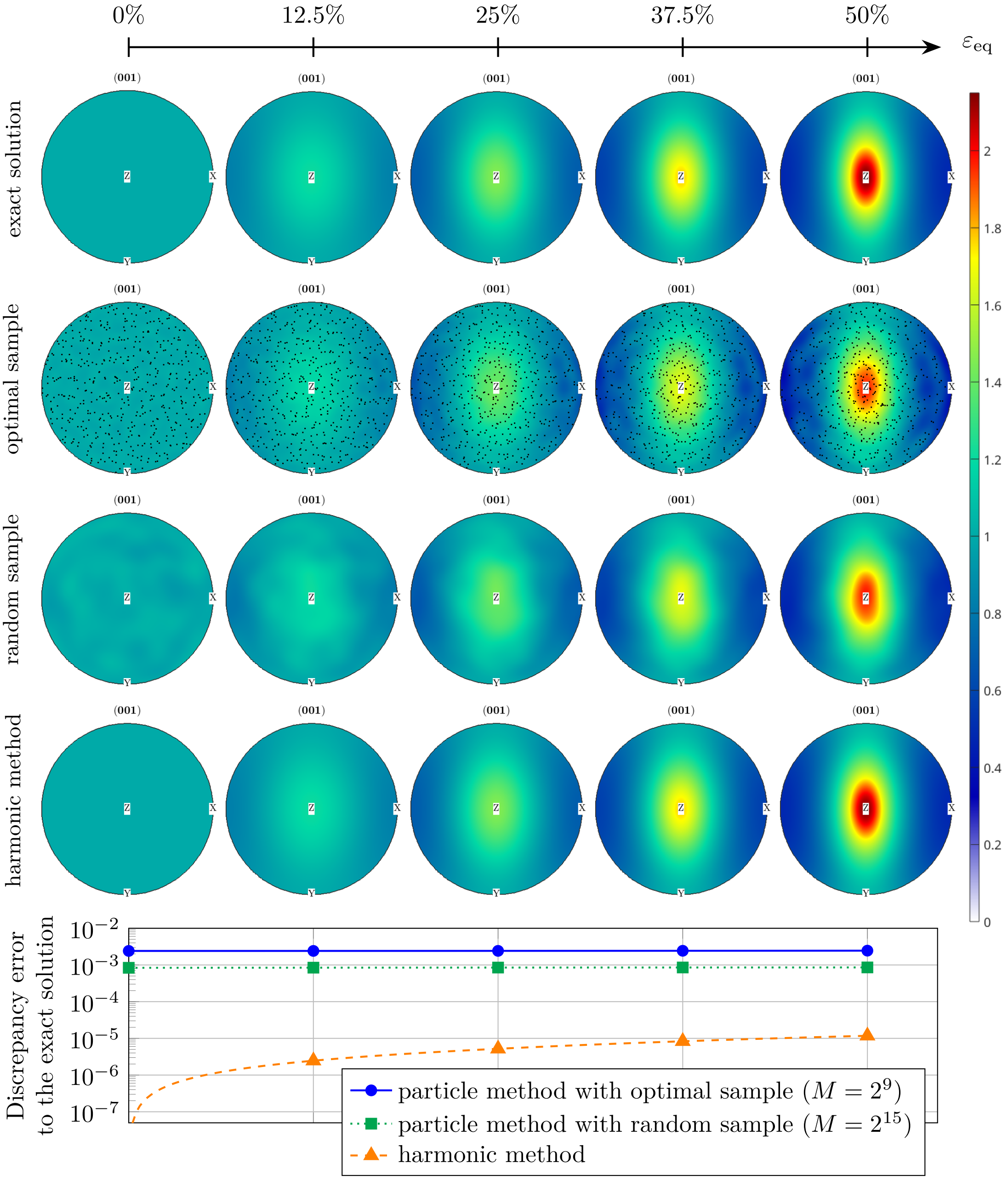
\begin{figure}[H]
  \edef\panelgap{\the\fontdimen2\font}%
  \begin{tikzpicture}[x=1pt,y=1pt]
    \pgfmathsetmacro{\wmp}{0.96*\linewidth}   
    \pgfmathsetmacro{\panelw}{0.18*\wmp}      
    \pgfmathsetmacro{\labelw}{0.04*\wmp}      
    \pgfmathsetmacro{\gap}{\panelgap}
    \pgfmathsetmacro{\pitch}{\panelw+\gap}
    \pgfmathsetmacro{\xzero}{0.5*(\wmp-\labelw-5*\panelw-5*\gap)+\labelw+\gap+0.5*\panelw}
    \pgfmathsetmacro{\xlast}{\xzero+4*\pitch}
    \pgfmathsetmacro{\xarrow}{\xlast+0.4*\pitch}
    \draw[-{Stealth[length=8pt,width=6pt]},thick] (\xzero,0) -- (\xarrow,0);
    \foreach \idx/\lab in {0/$0\%$,1/$12.5\%$,2/$25\%$,3/$37.5\%$,4/$50\%$}{%
      \pgfmathsetmacro{\xt}{\xzero+\idx*\pitch}
      \draw[thick] (\xt,4) -- (\xt,-4);
      \node[anchor=base] at (\xt,10) {\lab};
    }
    \node[anchor=base west] at ({\xarrow+5},0) {$\eps_{\mathrm{eq}}$};
    \useasboundingbox (0,-6) rectangle (\wmp,18);
  \end{tikzpicture}\\[0.1cm]
  \begin{minipage}{0.96\textwidth}
  \centering
  \makebox[0.04\textwidth]{\rotatebox{90}{\parbox{0.198\textwidth}{\centering\small exact solution}}}
  \begin{subfigure}[t]{0.18\textwidth}
    \centering
    \includegraphics[width = \textwidth]{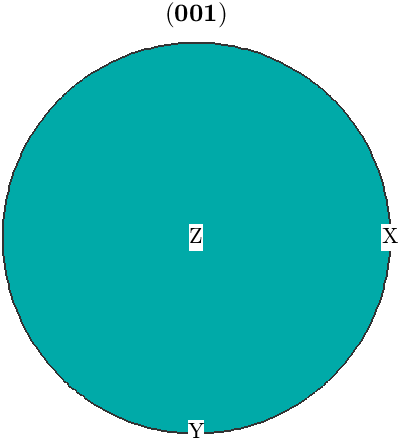}
  \end{subfigure}
  \begin{subfigure}[t]{0.18\textwidth}
    \centering
    \includegraphics[width = \textwidth]{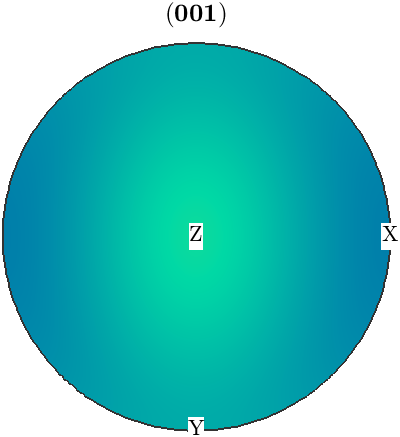}
  \end{subfigure}
  \begin{subfigure}[t]{0.18\textwidth}
    \centering
    \includegraphics[width = \textwidth]{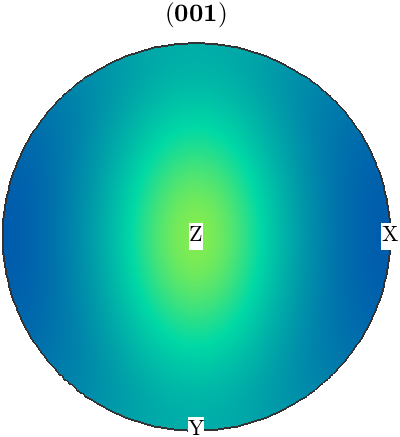}
  \end{subfigure}
  \begin{subfigure}[t]{0.18\textwidth}
    \centering
    \includegraphics[width = \textwidth]{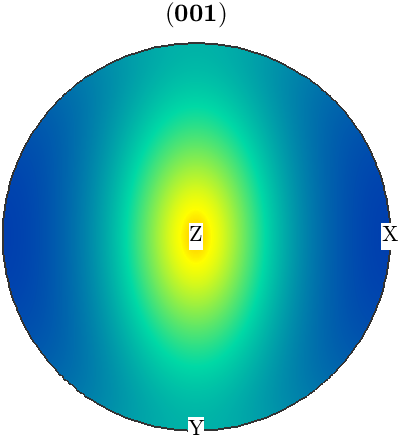}
  \end{subfigure}
  \begin{subfigure}[t]{0.18\textwidth}
    \centering
    \includegraphics[width = \textwidth]{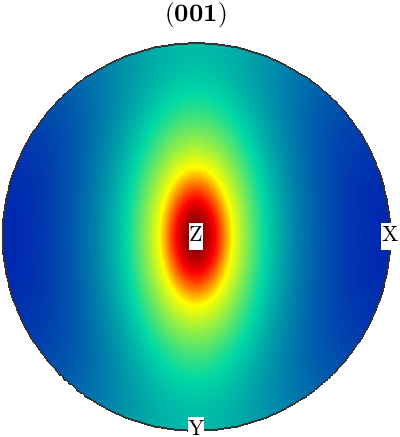}
  \end{subfigure}\\[0.2cm]
  \makebox[0.04\textwidth]{\rotatebox{90}{\parbox{0.198\textwidth}{\centering\small optimal sample}}}
  \begin{subfigure}[t]{0.18\textwidth}
    \centering
    \includegraphics[width = \textwidth]{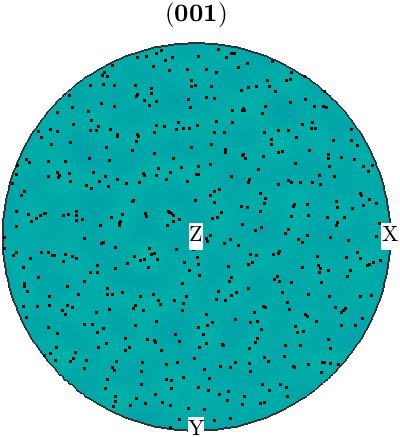}
  \end{subfigure}
  \begin{subfigure}[t]{0.18\textwidth}
    \centering
    \includegraphics[width = \textwidth]{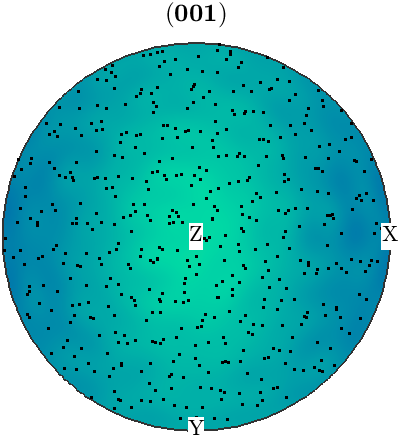}
  \end{subfigure}
  \begin{subfigure}[t]{0.18\textwidth}
    \centering
    \includegraphics[width = \textwidth]{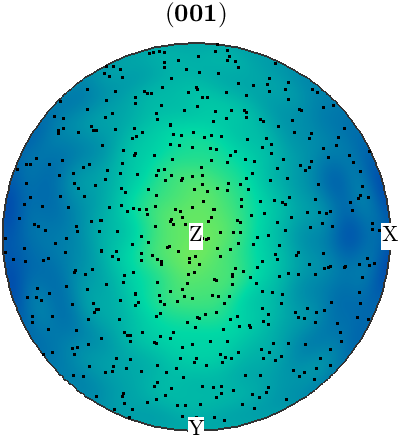}
  \end{subfigure}
  \begin{subfigure}[t]{0.18\textwidth}
    \centering
    \includegraphics[width = \textwidth]{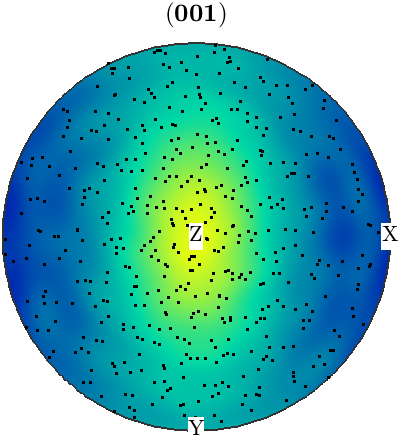}
  \end{subfigure}
  \begin{subfigure}[t]{0.18\textwidth}
    \centering
    \includegraphics[width = \textwidth]{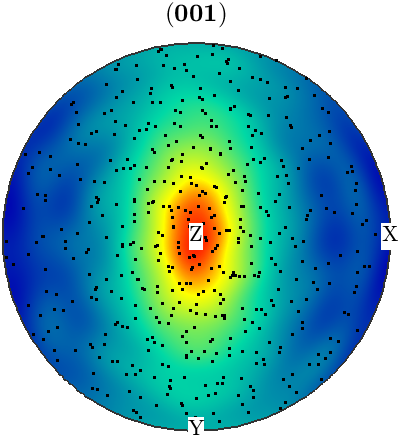}
  \end{subfigure}\\[0.2cm]
  \makebox[0.04\textwidth]{\rotatebox{90}{\parbox{0.198\textwidth}{\centering\small random sample}}}
  \begin{subfigure}[t]{0.18\textwidth}
    \centering
    \includegraphics[width = \textwidth]{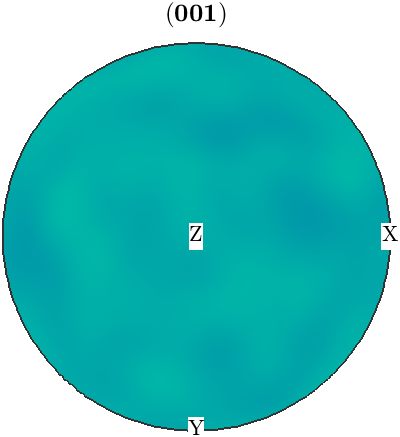}
  \end{subfigure}
  \begin{subfigure}[t]{0.18\textwidth}
    \centering
    \includegraphics[width = \textwidth]{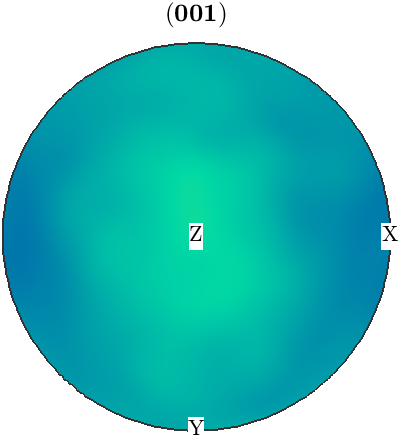}
  \end{subfigure}
  \begin{subfigure}[t]{0.18\textwidth}
    \centering
    \includegraphics[width = \textwidth]{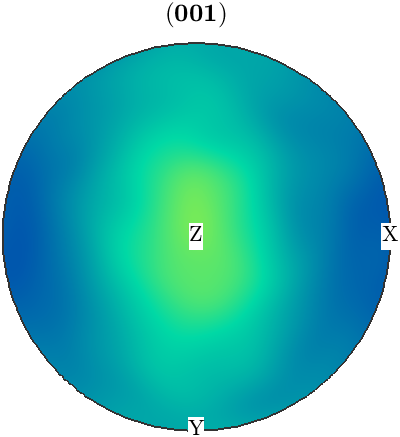}
  \end{subfigure}
  \begin{subfigure}[t]{0.18\textwidth}
    \centering
    \includegraphics[width = \textwidth]{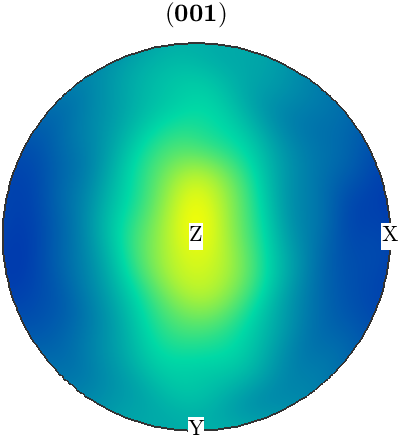}
  \end{subfigure}
  \begin{subfigure}[t]{0.18\textwidth}
    \centering
    \includegraphics[width = \textwidth]{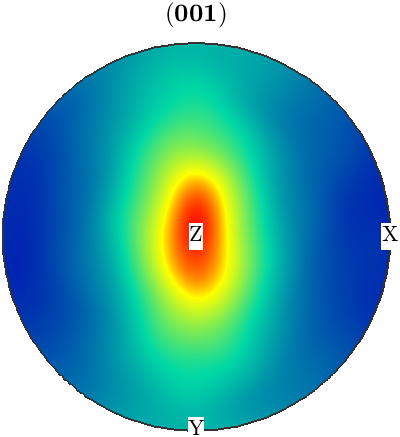}
  \end{subfigure}\\[0.2cm]
  \makebox[0.04\textwidth]{\rotatebox{90}{\parbox{0.198\textwidth}{\centering\small harmonic method}}}
  \begin{subfigure}[t]{0.18\textwidth}
    \centering
    \includegraphics[width = \textwidth]{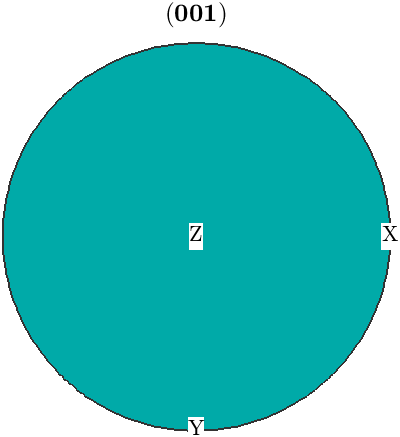}
  \end{subfigure}
  \begin{subfigure}[t]{0.18\textwidth}
    \centering
    \includegraphics[width = \textwidth]{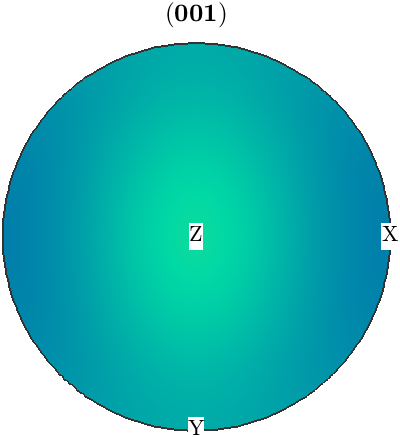}
  \end{subfigure}
  \begin{subfigure}[t]{0.18\textwidth}
    \centering
    \includegraphics[width = \textwidth]{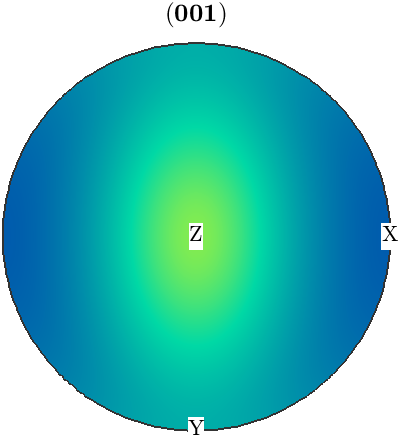}
  \end{subfigure}
  \begin{subfigure}[t]{0.18\textwidth}
    \centering
    \includegraphics[width = \textwidth]{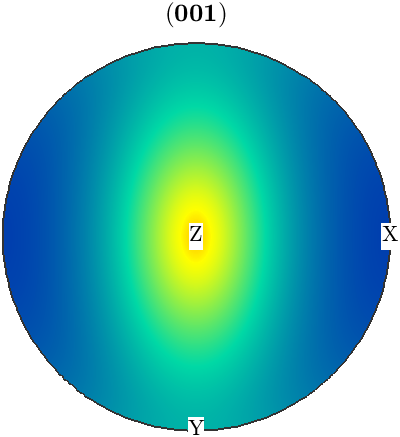}
  \end{subfigure}
  \begin{subfigure}[t]{0.18\textwidth}
    \centering
    \includegraphics[width = \textwidth]{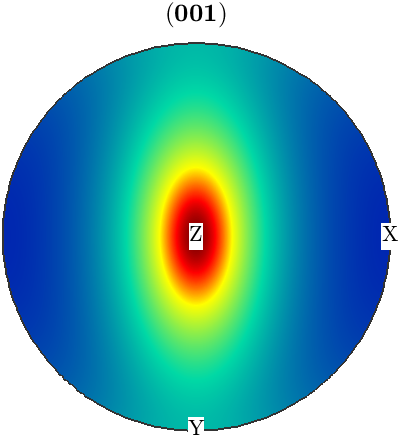}
  \end{subfigure}\\[0.2cm]
  \begin{subfigure}[t]{\textwidth}
    \IfDataExists[0.3]{Matlab/PlasticityOlivine/SimulationError.txt}{%
    \begin{tikzpicture}[x=1pt,y=1pt]
      \pgfmathsetmacro{\wmp}{\linewidth}
      \pgfmathsetmacro{\panelw}{0.18*\wmp}
      \pgfmathsetmacro{\labelw}{0.04*\wmp}
      \pgfmathsetmacro{\gap}{\panelgap}
      \pgfmathsetmacro{\pitch}{\panelw+\gap}
      \pgfmathsetmacro{\xzero}{0.5*(\wmp-\labelw-5*\panelw-5*\gap)+\labelw+\gap+0.5*\panelw}
      \pgfmathsetmacro{\axisw}{219/50*\pitch}
      \useasboundingbox (0,-0.8cm) rectangle (\wmp,{2.8cm+6pt}); 
      \begin{pgfinterruptboundingbox}
      \begin{axis}[
      at={(\xzero pt,0pt)},
      anchor=south west,
      scale only axis,
      width=\axisw pt,
      height=2.8cm,
      ylabel={Discrepancy error\\to the exact solution},
      ylabel style={align=center},
      xmin=0,
      xmax=219,
      ymode=log,
      ymin=5*10^-8,
      ymax=0.01,
      xtick={0,50,100,150,200},
      xticklabels={,,,,},
      ytick={1e-7,1e-6,1e-5,1e-4,1e-3,1e-2},
      ytick pos=left,
      grid=major,
      legend cell align=left,
      legend style={at={(0.985,0.28)}}
      ]
        \addplot[blue,thick,mark=*,mark options={solid},
        mark indices={1,51,101,151,201},
        legend image post style={mark indices={2}}] table[x=iteration, y=err_discr_Opt]
        {Matlab/PlasticityOlivine/SimulationError.txt};
        \addlegendentry{particle method with optimal sample ($M=2^{9}$)}
        \addplot[Green,thick,dotted,mark=square*,mark options={solid},
        mark indices={1,51,101,151,201},
        legend image post style={mark indices={2}}] table[x=iteration, y=err_discr_Rand_2^15]
        {Matlab/PlasticityOlivine/SimulationError.txt};
        \addlegendentry{particle method with random sample ($M=2^{15}$)}
        \addplot[orange,thick,dashed,mark=triangle*,mark options={solid}, mark size = 3pt,
        mark indices={49,99,149,199},
        legend image post style={mark indices={2}}] table[x=iteration, y=err_discr_Harm]
        {Matlab/PlasticityOlivine/SimulationError.txt};
        \addlegendentry{harmonic method}
      \end{axis}
      \end{pgfinterruptboundingbox}
    \end{tikzpicture}}
    \hfill
  \end{subfigure}
  \end{minipage}
  \hspace*{-10pt}
  \begin{minipage}{0.01\textwidth}
    \centering
    \includegraphics[height=12.3cm,trim={31cm 0 0 0},clip]{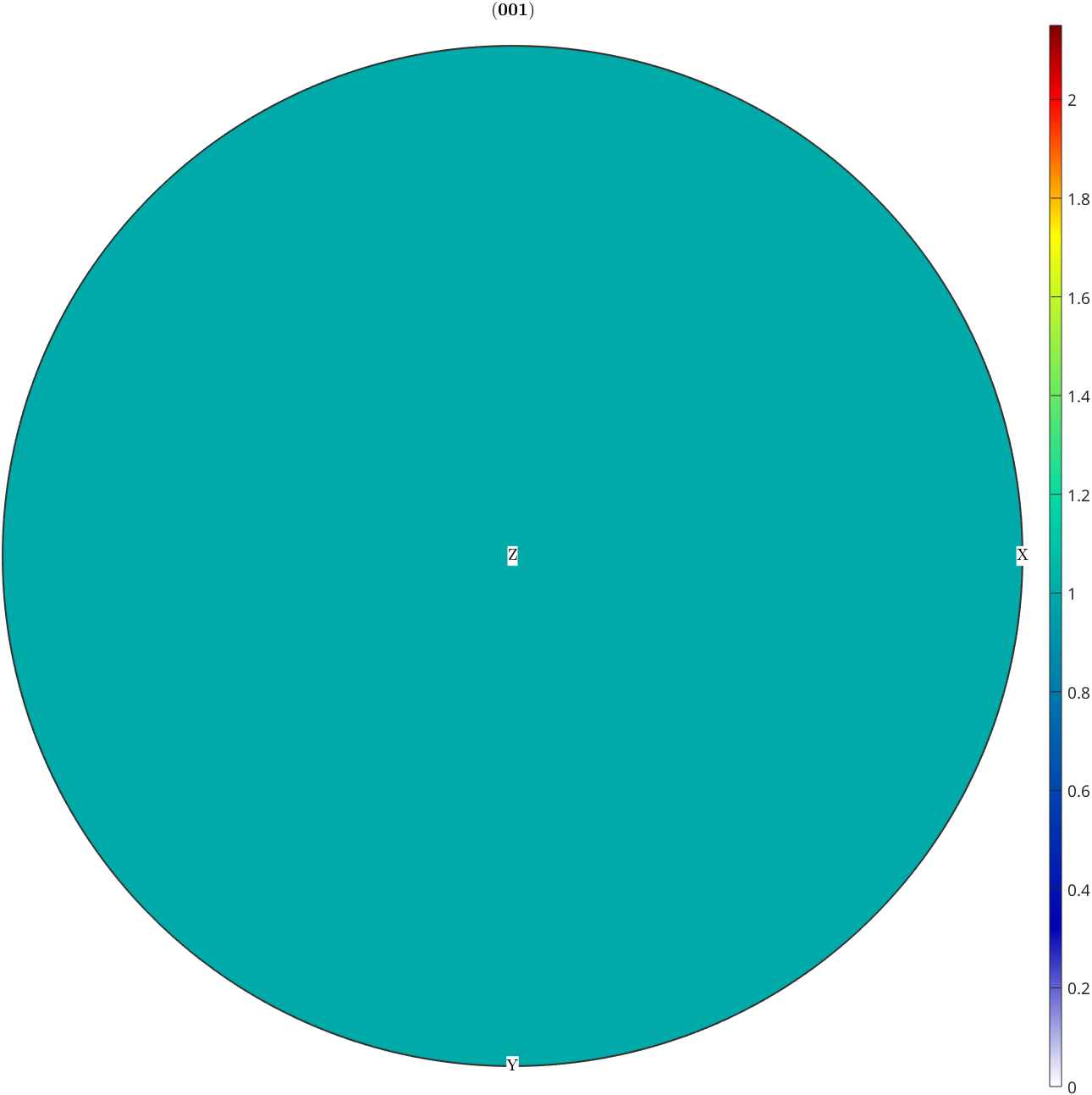}\\
    \vspace*{4cm}
  \end{minipage}
  \vspace{-0.5cm}
  \caption{Texture evolution of an initially uniform olivine aggregate deforming by single slip on $(001)[100]$ under the plane strain $\eps$, shown as $c$-axis pole figures.
    The deformation is parametrised by the accumulated von Mises equivalent strain $\eps_{\mathrm{eq}}$, ranging from the undeformed state up to $50\%$.
    First row: exact analytical solution of~\cite{Ribe2018}.
    Second row: particle method of \Cref{alg:ParticleOptimalMethod} with $M=2^{9}$ optimally sampled orientations with equal weights and their ODF reconstruction via kernel density estimation.
    Third row: particle method of \Cref{alg:ParticleMethod} with $M=2^{15}$ randomly sampled orientations and their ODF reconstruction via kernel density estimation.
    Fourth row: explicit Euler method of \Cref{alg:ExplicitEulerMethod} with bandwidth $L=48$. The diagram at the bottom shows the $\Lp{2}$-discrepancy error of all three methods with respect to the exact solution shown in the first row.}\label{fig:OlivineEvolution}
\end{figure}

We consider olivine with orthorhombic crystal symmetry and let it deform by slip on the single system $(001)[100]$ under the plane strain
\[ \eps = \braces*{\begin{smallmatrix} 0.5 & 0 & 0\\ 0 & 0 & 0\\ 0 & 0 & -0.5 \end{smallmatrix}},\]
i.e.\ extension along $x$ and shortening along $z$.
Denoting by $\mat S(\mat R) = (\mat R\vec b)\otimes(\mat R\vec n)$ the Schmid tensor of the slip system with slip direction $\vec b$ and slip plane normal $\vec n$ in specimen coordinates, the shear rate of a crystal of orientation $\mat R$ is $\dot\gamma(\mat R) = 2\scp{\mat S(\mat R)}{\eps}$ and the resulting spin tensor is the skew-symmetric part
\begin{equation}\label{eq:SingleSlipSpin}
  \mat W(\mat R) = -\dot\gamma(\mat R)\,\tfrac12\big(\mat S(\mat R)-\mat S(\mat R)^{\top}\big).
\end{equation}
The corresponding rotation vector $\vec\Omega(\mat R)$ follows from $\mat W = -\epsilon\cdot\vec\Omega$ as in the introduction, where $\epsilon$ is the Levi-Civita tensor.
Here, $\vec\Omega$ is time independent and it is expanded into a harmonic vector field of bandwidth $L=48$.
The deformation is computed within $N=200$ explicit Euler steps.
The exact solutions, the plasticity simulations obtained with the particle and harmonic methods, and their respective errors are shown in \Cref{fig:OlivineEvolution}.
The full time evolution is provided as a video in the accompanying repository, see the Code Availability section below.

Because the initial ODF is uniform, the kernel halfwidth in the particle method cannot be determined by fitting, as the approximation becomes increasingly accurate with increasing kernel width. We therefore choose a visually meaningful kernel halfwidth of $10^{\circ}$ for the de la Vall\'{e}e Poussin kernel.

All three algorithms reproduce the analytical solution qualitatively.
We assess the accuracy of the simulations by computing the $\Lp{2}$-discrepancy error of the simulated solutions with respect to the exact solution, as shown in the bottom row of \Cref{fig:OlivineEvolution}.
For the harmonic method, which yields an ODF, we compute it using \cref{eq:DiscrepancyFunctions}.
For the particle method, the discrepancy is computed on the transported orientations themselves, not on their kernel density reconstruction.
The two algorithms, however, produce errors in different ways.
\begin{itemize}
  \item The particle method of \Cref{alg:ParticleMethod} has two sources of error, both arising from discretization: time discretization and spatial discretization.
        The latter refers to the discretization of the ODF by a finite set of orientations.
        It is controlled by the number of orientations that one is willing to transport, and it is already visible at $t=0$, before the simulation starts.
        The kernel density estimation used for reconstructing the ODF before plotting also introduces an error.
        Note that it is used only to display the pole figures and does not enter the discrepancy error shown in the bottom row of the figure.

        The time discretization error, on the other hand, would be expected to build up during the simulation.
        In the present case, however, the overall error remains nearly constant over time.
        Hence, the sampling error dominates the time discretization error and thus limits the accuracy of the particle method.

  \item In contrast, the error of the harmonic method accumulates during the simulation, but it remains significantly smaller than the error of the particle method.
        The discrepancy error is zero at the beginning, as the initial ODF is band-limited and hence represented exactly, i.e.\ there is no spatial discretization error.
        Nevertheless, \Cref{alg:ExplicitEulerMethod} also has two sources of error: the discretization of time, which is first order in the step size $h=\tfrac1N$, and the truncation error of the updated ODF back to bandwidth $L$ after each iteration.
        Both errors are controlled by the parameters of the algorithm, namely $N$ and $L$.
\end{itemize}


\appendix

\phantomsection
\section*{Appendix}\label{appendix}

\phantomsection
\subsection*{Why Do We Use the Discrepancy?}\label{sec:WhyDiscrepancy}

To judge whether a weighted orientation set $(\mathcal R_{M},\omega)$ of orientations $\mathcal R_{M}=\set{\mat R_{1},\dots,\mat R_{M}}{}$ and corresponding weights $\omega_{1},\dots,\omega_{M}$ represents an ODF $f$ well, we need a notion of distance between the two.
Therefore, we first need a description of the orientation set as a distribution over orientation space, i.e.\ as an object of the same kind as the ODF.

\paragraph{How to represent a weighted orientation set as a distribution?}
We write the orientation set as the kernel density estimate
\[ \mu_{L}(\mat Q) = \sum_{m=1}^{M} \omega_{m}\, \psi_{L}\braces[\big]{\mat R_{m}^{-1}\mat Q}, \]
where the kernel $\psi_{L}$ of bandwidth $L$ is a radially symmetric function with its peak at the identity.
Each term $\omega_{m}\psi_{L}(\mat R_{m}^{-1}\mat Q)$ is therefore a peak centered at the orientation $\mat R_{m}$ that carries the volume fraction $\omega_{m}$.
Common choices for $\psi_{L}$ are the de la Vall\'ee Poussin, the von Mises-Fisher and the Abel-Poisson kernel, see~\cite{Hielscher2013}.
Instead, we use the Dirichlet kernel, which is particularly suitable for our harmonic framework.
More precisely, the above kernel density estimate is the convolution of the weighted orientation set with the kernel.
The strength of the Dirichlet kernel lies in the fact that, unlike the kernels above, it does not smooth.
Therefore, up to degree $L$, $\mu_{L}$ has the same harmonic coefficients as the orientation set itself.

\begin{figure}[H]
  \centering
  \IfDataExists[0.45]{Matlab/DiscrepancyVsL2/DirichletKernel.txt}{%
  \begin{tikzpicture}
    \begin{axis}[
      scale only axis = true, width = 7cm, height = 4cm,
      xlabel = {Rotation angle $\theta$ in degrees},
      ylabel = {$ \frac1{\psi_{L}(0)} \, \psi_{L}(\theta)$},
      xmin = 0, xmax = 90, xtick = {0,15,...,90},
      x tick label style = {font = \small},
      y tick label style = {font = \small},
      label style = {font = \small},
      grid = major, grid style = {gray!25},
      legend style = {font = \small, draw = gray!50},
      legend cell align = left]
      \addplot[thick, randblue] table[x = Omega, y = L4]  {Matlab/DiscrepancyVsL2/DirichletKernel.txt};
      \addlegendentry{$L=4$}
      \addplot[thick, optgreen] table[x = Omega, y = L8]  {Matlab/DiscrepancyVsL2/DirichletKernel.txt};
      \addlegendentry{$L=8$}
      \addplot[thick, orange]   table[x = Omega, y = L16] {Matlab/DiscrepancyVsL2/DirichletKernel.txt};
      \addlegendentry{$L=16$}
      \addplot[thick, optred]   table[x = Omega, y = L32] {Matlab/DiscrepancyVsL2/DirichletKernel.txt};
      \addlegendentry{$L=32$}
      \addplot[thick, violet]   table[x = Omega, y = L64] {Matlab/DiscrepancyVsL2/DirichletKernel.txt};
      \addlegendentry{$L=64$}
      \addplot[thick, black]   table[x = Omega, y = L128] {Matlab/DiscrepancyVsL2/DirichletKernel.txt};
      \addlegendentry{$L=128$}
    \end{axis}
  \end{tikzpicture}}
  \caption{The Dirichlet kernel $\psi_{L}$ of bandwidth $L$, normalized by its peak value $\psi_{L}(0)=\frac13(L+1)(2L+1)(2L+3)$. Since it is radially symmetric, it depends only on the rotation angle $\theta$. With increasing $L$, the width of its peak shrinks like $1/L$.}\label{fig:DirichletKernel}
\end{figure}
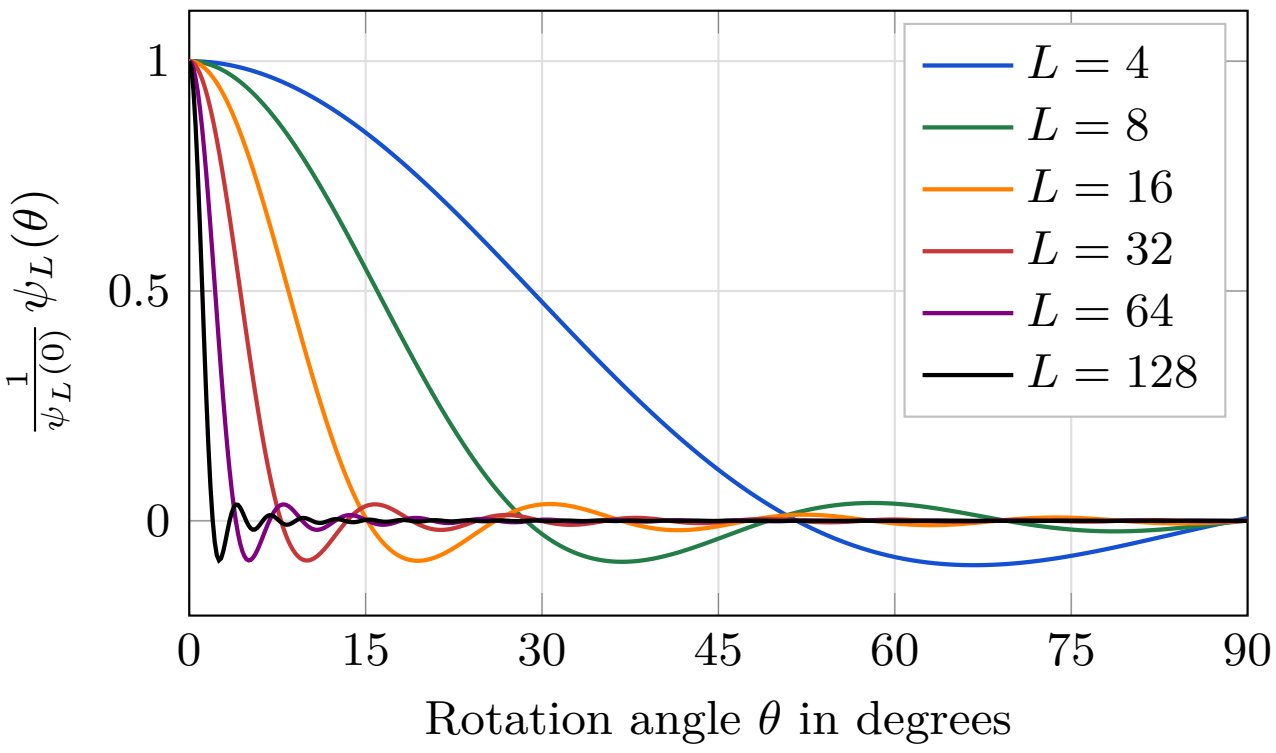

The larger we choose the bandwidth $L$ of the kernel, the higher and narrower its peak becomes, see \Cref{fig:DirichletKernel}, and in the limit $L\to\infty$ the kernel becomes infinitely narrow, i.e.\ a point mass.
In this limit, every term of $\mu_{L}$ concentrates its volume fraction $\omega_{m}$ entirely at the orientation $\mat R_{m}$, so that $\mu = \lim_{L\to\infty}\mu_{L}$ represents the orientation set exactly.

Thus, $\mu$ is a distribution of volume fractions over orientation space that sum to one, just like the ODF $f$.
It remains to measure the distance between the discrete texture $\mu$ represented by the sample and the continuous texture described by the ODF $f$.

\paragraph{How to measure the distance between two distributions?}

Geometrically, the most natural choice is the Wasserstein distance~\cite{Neumayer2023,Ehler2021,Quellmalz2024}.
It measures the minimal cost of transporting the volume fractions of the distribution $\mu$ into those of the distribution $f$.
The cost of moving a volume fraction grows with the misorientation angle by which it is moved.
In particular, if all orientations of a sample are rotated by a small misorientation angle, its Wasserstein distance to $f$ changes by at most this angle, which is exactly what one would expect from a physically meaningful error measure.
Computing the Wasserstein distance, however, requires the solution of an optimal transport problem and is therefore very expensive.

Instead, one often uses the closely related cap discrepancy~\cite{Graef2012,Graef2013}, which likewise provides a geometrically meaningful, misorientation-based measure of the error.
More precisely, let $B(r,\mat C)\subset\SO3$ denote the ball of radius $r$ about the center orientation $\mat C$, i.e.\ the set of all orientations whose misorientation angle to $\mat C$ is at most $r$.
For each such ball in orientation space we compare the volume fractions that $\mu$ and $f$ assign to it,
\begin{equation}\label{eq:VolumeFractionDifference}
  \Delta(r,\mat C) = \sum_{\mat R_{m}\in B(r,\mat C)}\omega_{m} ~~ - ~~ \frac1{8\pi^{2}}\int_{B(r,\mat C)} f(\mat R) \d{\mat R}.
\end{equation}
The cap discrepancy is the worst case of this mismatch,
\[ \disc_{\infty}(f,\mu) = \sup_{r\in[0,\pi]} \sup_{\mat C\in\SO3} \abs{\Delta(r,\mat C)}. \]
It thus measures exactly what one would check by hand, namely whether every ball of orientation space contains the correct fraction of the crystals.
However, the supremum has to be searched over all centers and radii, which is expensive, and the cap discrepancy is not differentiable with respect to the orientations, so that it is unsuitable as an objective for optimization.

A closely related error measure, which is much better suited to our harmonic setting, is the $\Lp{2}$-discrepancy.
Instead of taking the worst case, it averages the squared mismatch over all centers $\mat C$ and all radii $r$,
\[ \disc_{2}(f,\mu)^{2} = \frac1{8\pi^{2}}\int_{0}^{\pi}\int_{\SO3} \big|\Delta(r,\mat C)\big|^{2} \sin r \d{\mat C} \d{r}. \]
Its main advantage is a simple representation in the frequency domain~\cite{Graef2013,Dick2023,Ehler2021}.
Expanding both $f$ and $\mu$ into generalized spherical harmonics, one obtains
\begin{equation}\label{eq:Discrepancy}
  \disc_{2}(f,\mu)^{2} = \frac1{2\sqrt2\pi} \sum_{\ell=0}^{\infty}\sum_{k,k'=-\ell}^{\ell}\lambda_{\ell}\abs*{\harmCoeff{\mu}{\ell}{k}{k'} - \fhat{\ell}{k}{k'}}^{2},
\end{equation}
where $\lambda_{\ell}$ are the coefficients from \cref{eq:DiscrKernel}.

Using that the harmonic coefficients of $\mu$ are $\harmCoeff{\mu}{\ell}{k}{k'}=\sum_{m=1}^{M}\omega_{m}\conj{\WignerD{\ell}{k}{k'}(\mat R_{m})}$, we see that this is, truncated at degree $L$ and up to the factor $2\sqrt2\pi$, exactly the functional~\eqref{eq:MiniFunctionalE} we are minimizing when computing optimal samples.

Note that whenever we report a discrepancy in this paper, we truncate the sum in \cref{eq:Discrepancy} at degree $2L$, twice the bandwidth used in the respective computation, since the infinite sum cannot be evaluated.

The discrepancy between two ODFs $f_{1}$ and $f_{2}$ is defined in the same way, with
\begin{equation}\label{eq:DiscrepancyFunctions}
  \Delta(r,\mat C) = \frac1{8\pi^{2}}\int_{B(r,\mat C)}  (f_{1} - f_{2})(\mat R) \d{\mat R}.
\end{equation}
This is consistent with \cref{eq:VolumeFractionDifference}, since $\mu$ also describes an ODF and
\[ \frac1{8\pi^{2}}\int_{B(r,\mat C)}  \mu(\mat R) \d{\mat R} = \lim_{L\to\infty}\sum_{m=1}^{M} \omega_{m} \, \frac1{8\pi^{2}}\int_{B(r,\mat C)}  \psi_{L}(\mat R_{m}^{-1}\mat R) \d{\mat R} = \sum_{\mat R_{m}\in B(r,\mat C)}\omega_{m}, \]
because the inner integral tends to $8\pi^{2}$ if $\mat R_{m}$ lies inside the ball and to zero if it lies outside.

\paragraph{Why is the discrepancy the right choice?}
To answer this question, we test in a simple experiment whether an error measure notices that a set of orientations does not belong to a given ODF.
Let $f$ be a unimodal ODF of halfwidth $10^{\circ}$ about a single orientation with respect to the cubic crystal symmetry $432$, let $\mathcal R_{M}$ be a set of $M=512$ orientations drawn at random from $f$, and let
\[ f_{\delta}(\mat R) = f(\mat R_{\delta}^{-1}\mat R) , \qquad \mat R_{\delta} \text{ a rotation by the angle } \delta , \]
be the ODF of the same texture, but measured on a specimen that was mounted with a misalignment of $\delta$.
Does the error measure notice that the orientations $\mathcal R_{M}$ belong to $f$ and not to $f_{\delta}$?

We compare four error measures.
The first two are built from the functional~\eqref{eq:MiniFunctionalE} and differ in the weights $\lambda_{\ell}$, i.e.\ they correspond to the two choices discussed in \Cref{sec:Compactification}:
\begin{enumerate}[label=(\alph*)]
  \item The weights $\lambda_{\ell}$ of the distance kernel from~\eqref{eq:DiscrKernel} yield the \emph{$\Lp{2}$-discrepancy} $\disc_{2}$ from~\cref{eq:Discrepancy}.
  \item The \emph{Dirichlet} weights $\lambda_{\ell}\equiv1$, which underlie the compactification criterion of~\cite{Knezevic2015,Knezevic2024,Eghtesad2018}, yield the plain $\Lp{2}$-distance between $f$ and the Dirichlet kernel density estimate $\mu_{L}$.
\end{enumerate}
The third is the error most often reported in practice:
\begin{enumerate}[label=(\alph*),start=3]
  \item the relative $\Lp{2}$-error $\norm{f-\tilde f}/\norm{f}$, cf.~\eqref{eq:L2-error}, between $f$ and the \emph{kernel density estimate} $\tilde f$, i.e.\ $\mu_{L}$ from above with a de la Vall\'ee Poussin kernel in place of the Dirichlet kernel.
        In contrast to the Dirichlet kernel, this kernel is non-negative and smooths: it blurs every point mass into a peak of a given halfwidth, so that $\tilde f$ is a smooth ODF that looks like $f$ and can be compared with it directly.
        Its halfwidth is chosen optimally for every sample and every ODF individually, so that no pairing is penalized by a badly tuned kernel.
\end{enumerate}
The fourth is the geometric reference discussed above:
\begin{enumerate}[label=(\alph*),start=4]
  \item the Wasserstein distance $W_{1}$ between $f$ and $\mu$, with the misorientation angle as transport cost.
\end{enumerate}

The results for $M=512$ orientations are shown in \Cref{fig:DiscvsL2}.
\Cref{fig:DiscvsL2_factor} shows, for every error measure $e$, the mean of $e(f_{\delta},\mathcal R_{M})$ over $100$ random samples divided by the mean of $e(f,\mathcal R_{M})$, i.e.\ the factor by which the error increases when the samples are compared with the misaligned ODF instead of the correct one.
\Cref{fig:DiscvsL2_statistical} turns this into a statistical test. Here, a misalignment counts as detected if $e(f_{\delta},\mathcal R_{M})$ exceeds the $95\%$ quantile of $e(f,\mathcal R_{M})$ over all samples, so that a correct pairing is wrongly rejected in $5\%$ of the cases.

\pgfplotsset{
  measDiscr/.style  = {optred,   thick, mark = *,         mark size = 1.9pt,
    mark options = {solid, draw = optred, fill = optred}},
  measDirich/.style = {randblue, thick, mark = square*,   mark size = 1.8pt,
    mark options = {solid, draw = randblue, fill = randblue}},
  measL2/.style   = {optgreen, thick, mark = triangle*, mark size = 2.2pt,
    mark options = {solid, draw = optgreen, fill = optgreen}},
  measW1/.style   = {orange, thick, densely dotted, mark = diamond*, mark size = 2.2pt,
    mark options = {solid, draw = orange, fill = orange}},
  measAxis/.style = {
    scale only axis = true, width = 4.6cm, height = 4.2cm,
    x tick label style = {font = \small},
    y tick label style = {font = \small},
    label style = {font = \small},
    grid = major, grid style = {gray!25}},
}

\begin{figure}[H]
  \centering
  \ref{measLegend}\\[0.5em]
  \begin{subfigure}[t]{0.47\textwidth}
    \IfDataExists[0.7]{Matlab/DiscrepancyVsL2/Contrast.txt}{%
    \begin{tikzpicture}
      \begin{semilogyaxis}[measAxis,
        xlabel = {Misalignment $\delta$ in degrees},
        ylabel = {$e(f_{\delta},\mathcal R_{M})\,/\,e(f,\mathcal R_{M})$},
        xmin = 0, xmax = 8.4,
        xtick = {0,2,4,6,8}, minor xtick = {1,3,5,7},
        ymin = 0.95, ymax = 10,
        ytick = {1,2,4,8}, yticklabels = {$1$,$2$,$4$,$8$},
        yminorticks = false,
        legend style = {font = \small, draw = gray!50,
          /tikz/every even column/.append style = {column sep = 1.2em}},
        legend cell align = left,
        legend to name = measLegend, legend columns = 2,
        reverse legend]
        \addplot[measW1]     table[x = Delta, y = W1512]    {Matlab/DiscrepancyVsL2/Contrast.txt};
        \addlegendentry{(d) Wasserstein $W_{1}$}
        \addplot[measL2]     table[x = Delta, y = L2Opt512] {Matlab/DiscrepancyVsL2/Contrast.txt};
        \addlegendentry{(c) $\Lp{2}$ reconstruction error}
        \addplot[measDirich] table[x = Delta, y = Dirich512]{Matlab/DiscrepancyVsL2/Contrast.txt};
        \addlegendentry{(b) Dirichlet ($\lambda_{\ell}\equiv1$)}
        \addplot[measDiscr]  table[x = Delta, y = DiscrL512]{Matlab/DiscrepancyVsL2/Contrast.txt};
        \addlegendentry{(a) $\Lp{2}$-discrepancy}
      \end{semilogyaxis}
    \end{tikzpicture}}
    \subcaption{Factor by which each error measure $e$ increases when it is
      evaluated against the misaligned ODF $f_{\delta}$ instead of the correct ODF $f$.}\label{fig:DiscvsL2_factor}
  \end{subfigure}
  \hfill
  \begin{subfigure}[t]{0.47\textwidth}
    \IfDataExists[0.7]{Matlab/DiscrepancyVsL2/Detection.txt}{%
    \begin{tikzpicture}
      \begin{axis}[measAxis,
        xlabel = {Misalignment $\delta$ in degrees},
        ylabel = {Detected fraction},
        xmin = 0, xmax = 5.2,
        xtick = {0,1,2,3,4,5}, minor xtick = {0.5,1.5,2.5,3.5,4.5},
        ymin = 0, ymax = 1.05]
        \addplot[measW1]     table[x = Delta, y = W1512]    {Matlab/DiscrepancyVsL2/Detection.txt};
        \addplot[measL2]     table[x = Delta, y = L2Opt512] {Matlab/DiscrepancyVsL2/Detection.txt};
        \addplot[measDirich] table[x = Delta, y = Dirich512]{Matlab/DiscrepancyVsL2/Detection.txt};
        \addplot[measDiscr]  table[x = Delta, y = DiscrL512]{Matlab/DiscrepancyVsL2/Detection.txt};
        \draw[black, densely dashed]
        ({rel axis cs:0,0} |- {axis cs:1,0.05}) --
        ({rel axis cs:1,0} |- {axis cs:1,0.05});
      \end{axis}
    \end{tikzpicture}}
    \subcaption{Fraction of samples for which the misalignment is detected by a
      statistical test that wrongly rejects a correct pairing in $5\%$ of the cases (dashed line).}\label{fig:DiscvsL2_statistical}
  \end{subfigure}
  \caption{The four error measures (a)--(d) applied to sets $\mathcal R_{M}$ of $M=512$ orientations drawn at random from a unimodal ODF $f$ of halfwidth $10^{\circ}$.
    Every data point is computed from $100$ independently drawn sets $\mathcal R_{M}$.
    Measure (a) is the $\Lp{2}$-discrepancy, measure (b) the functional with $\lambda_{\ell}\equiv1$, measure (c) the $\Lp{2}$-error of a kernel density reconstruction with an individually optimized halfwidth, and measure (d) the Wasserstein distance $W_{1}$.}\label{fig:DiscvsL2}
\end{figure}

We see that among the three measures (a)--(c) that can be evaluated cheaply, the discrepancy is by far the most sensitive, which is why we use it both for computing optimal samples and for assessing their quality in this paper.
The Dirichlet functional (b), in contrast, hardly reacts to the misalignment at all.
Moreover, the discrepancy is in our experiment as sensitive as the Wasserstein distance (d), although it is much cheaper to compute.
This is remarkable, since the Wasserstein distance is the physically most meaningful of the four measures: it expresses the error directly as a misorientation angle, namely the mean angle by which the volume fractions of the sample have to be rotated to match the ODF.


\subsection*{Code Availability}
All algorithms presented in this paper are implemented in the MATLAB toolbox \texttt{MTEX}~7.2.0~\cite{MTEX}.
The numerical experiments were carried out using this implementation, and the corresponding scripts are available at \url{https://github.com/mtex-toolbox/mtex-paper/tree/master/EfficientSimulationOfTextureEvolution}.

\subsection*{Use of AI}
AI-based tools were used to check spelling and grammar and to improve the clarity of the English. They were not used to generate any scientific content.

\printbibliography

\end{document}